\documentclass{aa}
\let\linenumbers\relax
\usepackage[T1]{fontenc}
\usepackage{graphicx}
\usepackage{amsmath}
\usepackage{txfonts}
\usepackage{longtable,comment}
\usepackage{rotating}
\usepackage{pdflscape}
\usepackage{svg}
\usepackage{placeins}
\usepackage{enumitem}
\usepackage{url}
\usepackage{natbib}
\begin{document}

\title{Building Artificial Neural Networks to determine family membership of dark inner Main Belt families}

\author{Andrew Marshall-Lee\inst{1,2}\corrauth{andrew.marshall-lee@armagh.ac.uk}
\and Alexander Sivitilli\inst{1,3}
\and Apostolos Christou\inst{1}
\and Alice Humpage\inst{1,2}}

\institute{Armagh Observatory and Planetarium, College Hill, Armagh, BT61 9DG, United Kingdom
\and Department of Physics and Astronomy, Queen's University Belfast, University Rd, Belfast, BT7 1NN, County Antrim, United Kingdom
\and Inter-University Institute for Data Intensive Astronomy, University of Cape Town, Private Bag X3, Rondebosch, 7701, South Africa}
\titlerunning{IMB Asteroid Family ANN}
\authorrunning{Marshall-Lee et al.}
\date{Received XXX; accepted YYY}

\abstract
{Identification of Main Belt asteroid families is challenged by the increasing volume and diversity of available data that traditional clustering algorithms such as the Hierarchical Clustering Method (HCM) are not optimised to exploit.}
{We introduce a set of Multi-Layer Perceptron Artificial Neural networks (ANNs) as alternatives to the HCM in tackling the asteroid classification problem.}
{We compile a unified set of orbital and non-orbital information to train our ANNs. We further introduce measures such as repeated independent network realisations aggregated by plurality voting aimed at promoting algorithmic stability. The trained ANNs are then applied to a set of seven low-albedo asteroid families with semi-major axes $2.1<a<2.5$ au.}
{ANNs trained on orbital data alone fail to recover most or all labelled (i.e. core) family asteroids. When training is augmented by at least one physical/compositional feature set, ANNs recover >85\% of core family asteroids for all but one family, underlining the importance of non-orbital data in the asteroid classification problem. ANNs additionally identify numerous ``halo'' candidate asteroids, amounting to 5--50\% of family core size. Albedos and taxa of these halo candidates are consistently more similar to those of family core asteroids and differ from those of collocated background asteroids. Using albedo data in ANN training maximises Recall for families with $>$100 members, while smaller families benefit the most from colour information.}
{Artificial Neural Networks capable of recognising asteroid families can successfully expand the family catalogues obtained by Hierarchical Clustering with candidate members. Future ANN-enabled searches for family halos will benefit from observational surveys that extend our knowledge of asteroid physical features.}


\maketitle

\section{Introduction}
Over a century ago, \citet{Hirayama1918} noted that Main Belt asteroids cluster in orbital-element space. These clusters were interpreted as populations of common origin, and are now known as asteroid families \citep{Nes2015,Novakovi2022}. Families may form through catastrophic collisions \citep{Bottke2005}, rotational disruption \citep{Richardson1998,Pravec2010,Walsh2011,Jacobson2014}, or tidal breakup \citep{Richardson1998,Granvik2024}. In this work the focus is on collisionally derived families, important for understanding the history of the Main Belt \citep{Spoto2015} and the timing of a hypothesised early giant-planet migration \citep{Avdellidou2024}. Families have also been linked to bombardment episodes on planets and moons \citep{Bottkejr2005-mg} and to the sunward transport of primitive material that may have influenced the emergence of life on Earth \citep{Morbidelli2010,Changela2024}.

Families are also present among the Jupiter and Mars Trojans \citep{10.1007/978-94-011-1148-5_12, Christou2013,Vokrouhlick2024b} and in the Kuiper Belt \citep{Brown2007, Levison2008}. In the near-Earth region, where frequent planetary encounters shorten the coherence lifetimes of orbital clusters to several tens of thousands of years \citep{Fu2005,Schunov2014,Humpage2024}, asteroid pairs from recent breakups have been identified within this population as well \citep{Moskovitz2019}. Typical impact speeds in the Main Belt are several km $\mbox{s}^{-1}$ \citep{Bottke1994} while hydrocode simulations show that fragments of a disrupted parent body escape at much lower velocities \citep[$\sim$0.1 km\,s$^{-1}$][]{Michel2001}. These fragments therefore form an orbital family of asteroids that remain close to the orbit of the original parent \citep{Bolin2017}.

The dynamical structure of asteroid families changes over time, as the solar-thermal Yarkovsky effect causes the semi-major axis $a$ to drift at a rate that scales with the diameter $D$ as $D^{-1}$ \citep{Opik1951,Bottke2006,Vok2015}. Asteroids with a prograde spin drift outward while retrograde rotators drift inward. At the same time, weak mean motion resonances with Mars and Jupiter give rise to size-independent chaotic diffusion that changes the eccentricity $e$ and inclination $I$ of the orbits \citep{MorbidelliNesvorny1999,Christou.et.al2022}. These processes act to disperse family member orbits, making older families progressively more difficult to identify \citep{Vokrouhlick2006}.

Most families to date have been identified with the Hierarchical Clustering Method (HCM), a single linkage clustering algorithm applied to the proper elements \citep{Zappala1990, Zappala1994}. 
HCM application was extended to non-orbital data by \citet{Carruba2013} and \citet{Nes2015}. Inclusion of colour parameters 
from the Sloan Digital Sky Survey (SDSS) catalogue \citep{Ivezic2002} and Wide-field Infrared Survey Explorer (WISE) albedo 
\citep{Masiero2011} in \citet{Carruba2013} made interloper removal up to $2\times$ more efficient than the standard HCM.

The HCM is notoriously prone to ``chaining'', the sudden capture of large groups of asteroids between algorithmic steps, extending beyond the true family boundary. Additionally, the HCM pairwise compute cost scales as $O(N^2)$, while trained ANNs scale as $O(N)$. With the expected availability of future data releases from the Gaia survey and data products from the Vera C. Rubin Observatory Legacy Survey in Space and Time (LSST), the computational challenge of clustering algorithms will be further exacerbated.

\citet{MARSHALLLEE2026116862} applied the HCM to a set of synthetic families inserted at different Main Belt locations, with algorithmic performance quantified through the metrics of accuracy, precision, and Recall (see Sec.~\ref{Validation} for definitions). The most important factor in successful recovery of family members was found to be the ratio of family-vs-background density in proper element space; for families $\sim$$4\times$ denser than the background, roughly 50\% of the original members were recovered. This result held at all ages tested. However, for families older than 2 Gyr it became necessary to artificially reduce the synthetic background in order to reach the same family-background contrast as with the younger families. These results underline the challenge faced by the HCM in identifying the ancient families and suggest that present family catalogues are incomplete with some old or well-dispersed families remaining unidentified.

An alternative means to identify asteroid families and, in addition, estimate their ages exploits the characteristic V-shape in $1/D$-vs-$a$ space caused by the  Yarkovsky effect \citep{Vokrouhlick2006,Bolin2017Vshape,Delbo2017}. \citet{Spoto2015} measured the ages of 37 families, finding that $\sim$70\% are younger than one billion years. The lack of older families may indicate an actual absence of ancient families, although limitations in current methods also play a role. 

Another factor complicating family identification is the presence of ``halos'' that envelop some families in orbital space \citep{Milani2014,2018Dermott}. Halo and core family asteroids have similar colours \citep{Parker2008}, suggesting that the former are family members misclassified as background asteroids. This has been examined for the Eos family \citep{broz2013} and for the Erigone family \citep{Carruba2015}. \citet{Deienno2021} applied the V-shape technique to a synthetic population of Main Belt asteroids, finding $\leq$50\% efficiency for $\gtrsim$3 Gyr old families for a typical background-relative family number density, while 0.5--2.5 Gyr old families are recovered with higher efficiency. The method is also able to identify older families, such as the Baptistina family \citep{Masiero2012} as well as the Zita and Athor primordial families \citep{Delbo2019, Avdellidou2022, Athanasopoulos2024}, collocated with younger groups.

The expected several-fold increase in the number of known asteroids from the Vera C. Rubin Observatory's LSST survey \citep{Ivezi2019} encourages development of new, Machine-Learning (ML) techniques for family identification.
In applying ML clustering algorithms to proper elements, \citet{Carruba2019}
found that returned labels matched the classical HCM in $\sim$90\% of cases and further identified six new families. In applying supervised classifiers to identify candidate halo members, \citet{Carruba2020} noted up to 97\% labelled set recovery.

This paper builds on the existing body of work in family identification by introducing and applying multilayer neural networks to the problem and by examining how orbital, photometric, albedo, and colour feature sets, as well as their combinations, affect catalogue recovery and halo identification. The paper proceeds as follows: Sec.~\ref{sec:ANNs} details ANNs and their application to asteroid surveys; Sec.~\ref{sec: methodology} details ANN construction and the compilation of datasets; Sec.~\ref{sec: results} presents our findings and Sec.~\ref{sec: conclusions} summarises directions for future work. 

\section{Artificial Neural Networks}\label{sec:ANNs}
ANNs and related classifiers work by mimicking the decision making processes in the human brain \citep{Rosenblatt1958} and offer potential workarounds to the limitations of traditional clustering algorithms \citep{Vujicic2020,Carruba2022,Novakovi2022}.
If neurons can be thought of as functions that receive a number as input and produce a new number as output, ANNs consist of layers of neurons connected by synapse-like weights that ``learn'' to approximate relationships between variables, a procedure commonly known as ``training'' (see Appendix~\ref{sec:ANN training} for a rigorous mathematical description). ANNs typically feature an input layer of neurons, an output layer, and an arbitrary number of intermediate ``hidden'' layers. Values passed as input to the network are subsequently modified by the neurons, weights, and biases at each hidden layer, finally coming to a total in the output layer. Networks consisting of 1-D vectors for input, hidden, and output layers are known as Multi-Layer Perceptrons
\cite[MLPs;][]{Rosenblatt1958}.

The benefit of using multi-variate features was established by \citet{Carruba2013}. 
ANNs are well-suited to multi-variate datasets and provide additional flexibility in how features are used. 
In \citet{Carruba2013} a fixed weighting was applied to all physical features equally. 
Owing to the very nature of the training process, each feature is tuned to its own set of weights, with the chosen decision boundary optimised per family. Whereas a distance cut-off is often applied in HCM-based surveys, ANNs provide direct probabilistic predictions of membership regardless of distance from the family centre, allowing diffuse halo members to be recovered without simultaneously needing to adjust cutoff values elsewhere. Each object is therefore classified independently without a transitive linkage step, making the method less susceptible to the chaining by which the HCM merges together groups of unrelated asteroids.

In \citet{Vujicic2020}, supervised ANNs were applied to reproduce asteroid family classifications obtained with the HCM algorithm. Feed-forward architectures trained on labelled family cores recovered compact, well-defined families with high fidelity, indicating that family structure is encoded in multi-variate feature space beyond simple distance metrics.
ANNs have similarly been used to infer physical properties of asteroids, such as the geometric albedo, from combined orbital and photometric data \citep{Murray2023}, thus demonstrating that physical characteristics correlate with dynamical environment and family membership in ways not captured by linear models. The apparent persistence of physically meaningful gradients  across asteroid populations in multi-dimensional feature space supports the use of Neural Networks to extract family-related structure that is not purely dynamical in origin. It should be noted, however, that such models are not optimised to identify dynamically evolved or spatially diffuse family members beyond nominal clustering cutoffs.

Despite their versatility, ANN use to-date focuses on specific asteroid dynamical properties using specialised input representations, or otherwise aims at reproducing HCM-derived clustering of proper elements. Comparatively little attention has been paid to systematic identification of family members 
far from the cores where family boundaries are poorly defined and algorithmic performance is suspect \citep{Milani2014}. The present work aims to determine whether ANNs can predict family membership in extended regions of orbital space, while keeping to physically plausible outcomes.

\section{Methodology}\label{sec: methodology}
We treat family identification as a supervised classification problem, with workflow stages as follows:
\begin{itemize}[leftmargin=*]
\item Building up of a unified catalogue (Sec.~\ref{sec:datasets}) combining orbital, physical and compositional data. 

\item Augmenting the catalogue with family membership information from \citet{Nes2015, Nesvorn2024} to define the supervised target classes and serve as training labels (Sec.~\ref{sec:datasets}). Catalogue asteroids not assigned to a family are grouped together into a background class.
\item Training an ``expert ensemble'' set of ANNs combining available feature data (Sec.~\ref{sec:mixture_of_experts}) to quantify family recovery dependence on feature type. A subset of these networks are utilised for halo analysis.
\item Repeated training runs and plurality voting (Sec.~\ref{sec:epoch_testing}) to further improve outcome robustness.
\item ANN performance validation via the degree of agreement with catalogue labels and by comparison of catalogue recovery with that of the HCM when applied to synthetic families (Secs.~\ref{Validation} and \ref{sec:hcm_comparison}).
\end{itemize}

\subsection{Data preparation}\label{sec:datasets}
ANNs perform better when trained with smaller, higher quality datasets than with larger sets of lower quality data \citep{Maier2023}. 
Our unified catalogue combines several well-vetted datasets: unique asteroid designations and absolute magnitudes $H$ from the Minor Planet Center's orbital database \citep{MPCORB2026}; proper orbital elements -- semi-major axis $a_p$, eccentricity $e_p$, and sine of proper inclination $\sin i_p$ -- from \citet{Nes2015} and \citet{Nesvorny2024}; and geometric albedo $p_{V}$
from the Near-Earth Object Wide-field Infrared Survey Explorer (NEOWISE) project \citep{neowise2019}. Additionally we used SDSS ugriz magnitudes and pre-derived $a^{\ast}$ colour indices\footnote{Defined as the first principal component of the colour distribution in $(r-i)$ vs $(g-r)$ space \citep{Parker2008} from the relationship in \citet{Ivezic2001}.} from the SDSS Moving Object Catalog \cite[MOC4;][]{sdss2020}, complemented by our own $(i-z)_{\mathrm{SDSS}}$ estimates derived from the SDSS filter magnitudes. If more than one set of albedo/diameter estimates was available for a given asteroid, those were averaged to yield a single value regardless of fit quality. SDSS magnitudes assigned a ``sentinel'' flag (a placeholder value marking an unreliable measurement) in the MOC4 were ignored, and only Gaia reflectances where the {\tt reflectance\_spectrum\_flag} parameter is equal to zero were used. Measurement uncertainties were not directly used as network input, but were nevertheless considered in the stability analysis (Sec.~\ref{sec:stability}).

Asteroids of the same taxonomic class tend to cluster in the space formed by $a^{\ast}$ and $(i-z)_{\mathrm{SDSS}}$ \citep{Parker2008,DeMeo2013}. Asteroid spectra from Gaia Data Release 3 \citep[DR3;][]{gaia_paper} were used to derive additional colour parameters through the methods in \citet{gaia_paper}. After excluding measurements outside the 450--750 nm range, a linear regression fit of the 550\,nm-normalised reflectances as a function of wavelength was performed using the {\tt scipy} package \citep{scipy} to determine the spectral slope $S_{\mathrm{Gaia}}$ in units of percent per 100\,nm \citep{gaia_paper}. Similarly, a synthetic colour index $(i - z)_{\mathrm{Gaia}}$ was computed through the expression
\begin{equation}\label{eq:gaia_colour}
(i - z)_\mathrm{Gaia} = 2.5\log_{10}\left(\frac{R_z}{R_i}\right),
\end{equation}
where $R_z$ and $R_i$ are interpolated Gaia reflectances at 893 and 748 nm, obtained by fitting a cubic smoothing spline to each spectrum \citep{gaia_paper}. Since the reflectances are normalised to the solar spectrum, Eq.~(\ref{eq:gaia_colour}) is the solar-corrected colour in the usual magnitude convention, $(i-z) = m_i - m_z = -2.5\log_{10}(R_i/R_z)$. It therefore has the same sign as $(i-z)_{\mathrm{SDSS}}$, becoming negative when the reflectance at 893\,nm falls below that at 748\,nm, as for asteroids with a 1\,$\mu$m absorption band. \citet{gaia_paper} refer to this quantity as $z-i$, following \citet{DeMeo2013}; here we write it as $(i-z)_{\mathrm{Gaia}}$ to follow the magnitude convention and to match $(i-z)_{\mathrm{SDSS}}$.
\begin{figure}
    \centering    \includegraphics[width=0.95\linewidth]{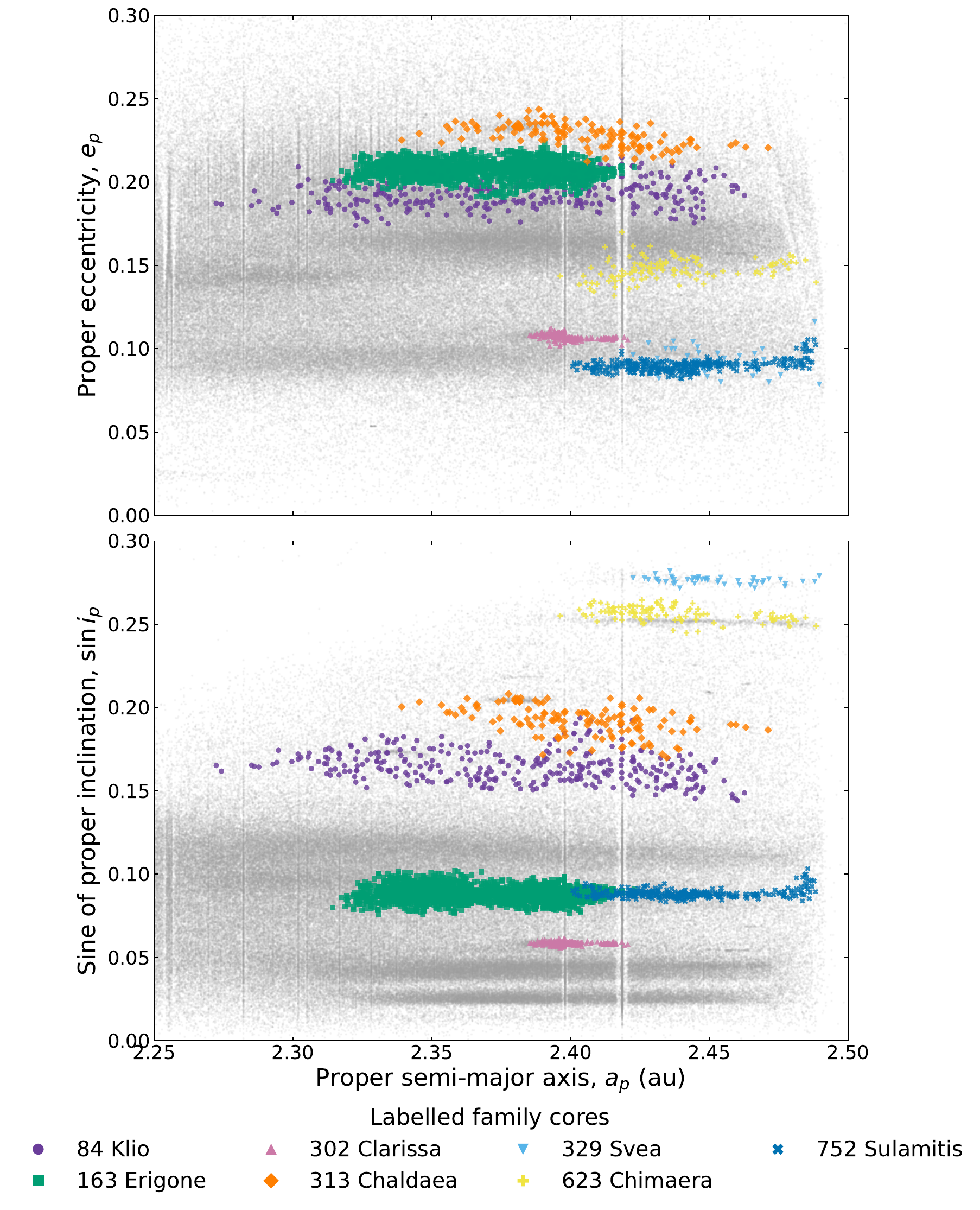}
    \vspace{-1mm}
    \caption{Proper semi-major axis versus proper eccentricity (top) and sine of proper inclination (bottom) of low-albedo inner Main Belt families examined in this work. Coloured symbols correspond to labelled family core members with remaining IMB asteroids shown as grey points.}   \label{fig:inner_belt_family_cores}
\end{figure}

Family membership labels were extracted from the \citet{Nes2015} and \citet{Nesvorn2024} catalogues.
For asteroids assigned to multiple families, the following procedure was followed: If the asteroid was assigned membership in both the 2015 and 2024 catalogues, we adopted the newer 2024 membership. If an asteroid belonged to multiple families in either the 2015 or 2024 catalogues, that membership corresponding to the higher-numbered parent asteroid was adopted in order to preserve nested family structure. Asteroids were cross-referenced between datasets using the identifiers available from each source, primarily the packed Minor Planet Center (MPC) designation and, where available, the asteroid number. 

As different catalogues do not always use the same naming convention,
we adopted a hierarchical approach with our object matching across different datasets. Exact identifier agreement was used where possible or equivalent alternative identifiers were used to resolve overlaps when one format was missing. This procedure allowed us to merge entries referring to the same asteroid across multiple databases while minimising duplicate or ambiguous matches. All datasets were thus merged into a single consistent table of dynamical, physical, and colour properties.

In this work we limit application of our models to the more observationally complete \citep[e.g.][]{Hendler2020} Inner Main Belt (IMB) of asteroids with semi-major axes 2.1$<$$a$$<$2.5 au.
The master dataset used for ANN training was the unified set of available orbital, physical, and family membership information described in Sec.~\ref{sec:datasets}. Depending on the hyperparameterisation elaborated upon in Sec.~\ref{hyperparameter}, a fraction of the data was withheld to compute validation Loss. For monitoring training progress, validation Loss was used to compare between models and identify overfitting. Once trained, ANNs were applied to the full unified dataset 
with catalogue family labels withheld from the prediction step, and all performance indicators are measured with the training sample included. Each asteroid was passed through the trained network as input and assigned a predicted family class as output. 

Following application of the trained models to the IMB asteroid set, we carry out a focused validation of model predictions on the set of compositionally primitive, low-albedo families investigated in \citet{Delbo2023}. 
We further remove Polana and Eulalia \citep{Walsh2013}, Tamara \citep{Novakovi2017} and the Primordial family \citep{Delbo2017} where membership was determined with a different set of criteria than in \citet{Nes2015} and are left with Chaldaea, Chimaera, Clarissa, Erigone, Klio, Sulamitis \& Svea. These families hold between 50 and 1,800 members each and, except for the Klio-Chaldaea pair, do not overlap in orbital $a_p$-$e_p$-$\sin i_p$ space (Fig.~\ref{fig:inner_belt_family_cores}). Using Eq.~1 of \citet{Nes2015} with derived parameters from their Table 2 and mean family geometric albedos $\bar{p}_{V}$ (0.054--0.069) from \citet{Delbo2023} we find that five of the families are $<$500 Myr old to within $1\sigma$ uncertainty, while Klio and Chaldaea straddle the 1 Gyr mark with respective ages of 802$\pm$267 and 1067$\pm$535 Myr. The relative compactness, compositional similarity and age parity on one hand but different sizes and orbital locations on the other make this set suitable for vetting ANN performance.

\subsubsection{KNN imputation of Gaia and SDSS colours}\label{sec:knn}

The Gaia DR3 and SDSS catalogues contain $60,518$ and $97,529$ asteroids respectively.
 More
than half of the asteroids in each catalogue lack colour measurements in the other.
To mitigate against potential biases arising from the completeness disparity, prior to training we filled in, or imputed, missing colour data using k-nearest neighbour (KNN) regression \citep{Beretta2016, CUBILLOS2022117298}.  We refer the reader to Appendix~\ref{sec:knn_theory} for a theoretical description
of the procedure, where an example of its application is also provided. 

\begin{figure}
    \centering
    \includegraphics[width=0.99\columnwidth]{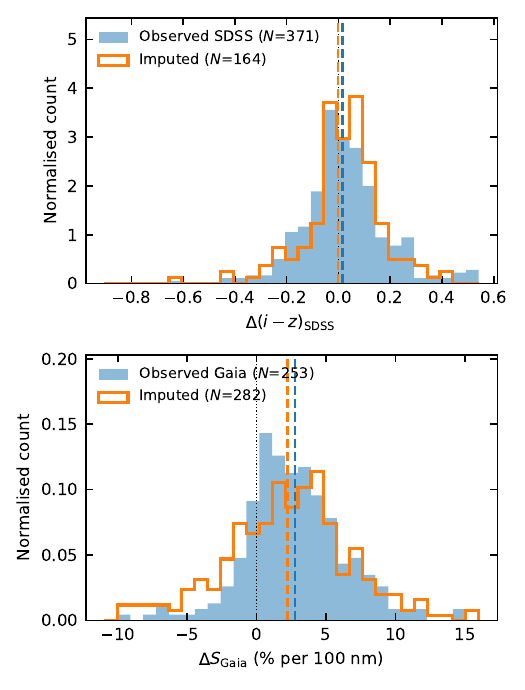}
    \vspace{-6mm}
    \caption{Distributions of differences between DES colours from \citet{10.1093/mnras/stad3466} and the observed (blue) and KNN-imputed (orange) colours in our catalogue, for $(i-z)_{\mathrm{SDSS}}$ (top) and $S_{\mathrm{Gaia}}$ (bottom). Dashed lines mark the mean of each distribution and the dotted line marks the zero datum.}
    \label{fig:des_differences}
\end{figure}
\begin{figure*}
\centering
\includegraphics[width=0.94\linewidth]{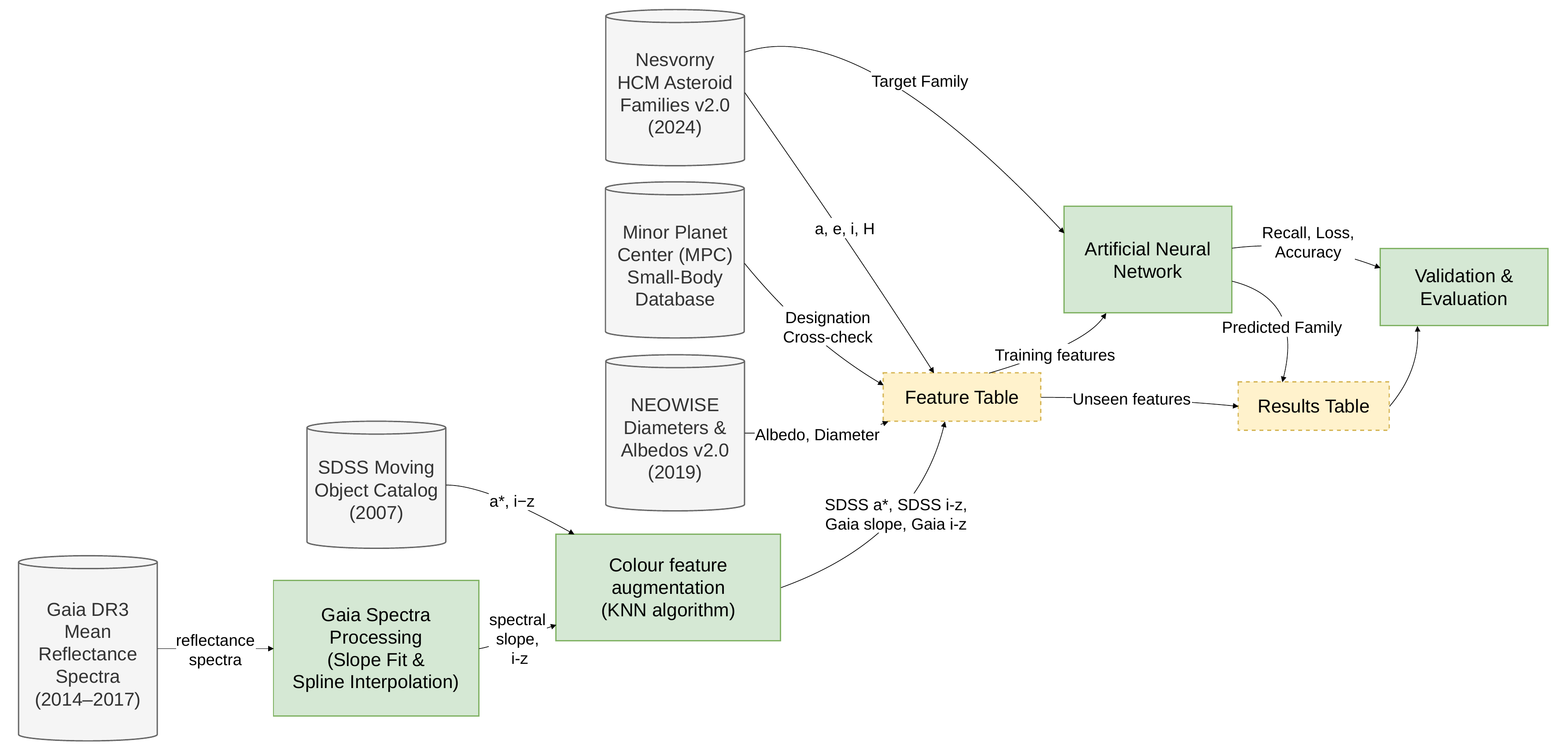}
\caption{Schematic overview of the entire data-processing and classification pipeline. Raw data products (cylinders) are merged into a single feature table while others undergo intermediate processing. Final predicted classifications are then exported together with unseen features and ANN performance data (Recall, Loss and Accuracy) for validation.}
\label{fig:data_pipeline}
\end{figure*}

The correlation between $S_{\mathrm{Gaia}}$ and SDSS $a^{\ast}$ was used to reconstruct missing slope information for asteroids where only $a^{\ast}$ was available. The reverse mapping was likewise applied, estimating missing $a^{\ast}$ values from available $S_{\mathrm{Gaia}}$ values. A separate bi-directional KNN model was also trained to reconstruct $(i-z)_{\mathrm{SDSS}}$ values from $(i-z)_{\mathrm{Gaia}}$ measurements and vice versa, when only one feature was known. KNN imputation was applied to the full catalogue before the training/validation split described in Sec.~\ref{hyperparameter}. Since the imputation uses only colour data and not the family labels, no membership information passes between the two sets. This results in a reduction of validation Loss, however we note this is not the metric by which we ultimately assess network performance (see Sec.~\ref{sec: feature tests}).
The final asteroid sample with both SDSS and Gaia information including imputed colours contained 138,401 asteroids. 
Ultimately, after limiting asteroids to the IMB and imputing colour data, our training set consisted of entries listed in Table~\ref{tab:parameter_table}. An overview of our unified data catalogue is shown in Fig.~\ref{fig:data_pipeline}.

Measured and imputed data were compared with colours in \citet{10.1093/mnras/stad3466} derived from Dark Energy Survey (DES) data,  see also Section~\ref{sec:taxonomy_validation}. 
Of 2,127 asteroids with DES colours in our catalogue, 371 have $(i-z)_{\mathrm{SDSS}}$ measurements with that quantity imputed for 164 asteroids. For the spectral slope $S_{\mathrm{Gaia}}$ those numbers were 253 (observed) and 282 (imputed) respectively. The colour difference distributions are shown in Fig.~\ref{fig:des_differences}. Respective population averages for the SDSS data were $\langle\Delta(i-z)_{\mathrm{DES,Imp}}\rangle$\,$=$\,$-0.001$\,$\pm$\,$0.240$ (imputed) and $\langle\Delta(i-z)_{\mathrm{DES,SDSS}}\rangle=0.016$\,$\pm$\,$0.276$ (observed) while for $S_{\mathrm{Gaia}}$ we obtain $\langle\Delta S_{\mathrm{DES,Imp}}\rangle$\,$=$\,$2.2$\,$\pm$\,$5.0$\,\% and $\langle\Delta S_{\mathrm{DES,Gaia}}\rangle$\,$=$\,$2.8\pm4.5$\,\% per 100\,nm respectively. Mean offset and scatter of imputed data residuals mirror those of the observations, indicating that the imputation introduces no bias beyond that already present in the measurements. A 2--3\,\%\,per\,100\,nm positive offset in spectral slope (Fig.~\ref{fig:des_differences}) is common to both imputed and observed data and therefore intrinsic to the Gaia-to-DES calibration and not caused by the imputation.
\begin{table}
\centering
\caption{Asteroid features used in this work.}
\label{tab:parameter_table}
\begin{tabular}{p{0.16\textwidth}r} %
\hline
Parameter & Combined $N$ \\
\hline
$a_{p}$ (au), $e_{p}$, $\sin{i}_{p}$, $H$ & 319,199 \\
        $p_{V}$, $D$  & 29,065 \\
        $a^{\ast}$, $S_{\mathrm{Gaia}}$  & 47,018\\
        $(i-z)_{\mathrm{SDSS}}$, $(i-z)_{\mathrm{Gaia}}$  & 47,037 \\
		\hline
	\end{tabular}
    \tablefoot{The quantity $N$ counts  asteroids with $2.1$$<$$a_p$$<$$2.5$ au of the combined original and imputed dataset.}
\end{table}

\subsection{ANN design}
\begin{figure*}
\centering
\includegraphics[width=0.82\linewidth]{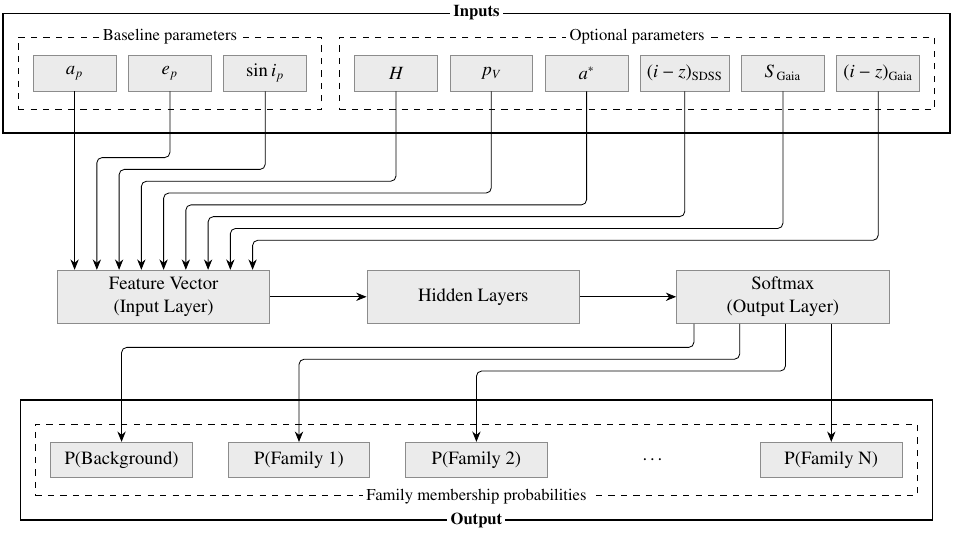}
\caption{Schematic representation of the neural-network classifier used to estimate asteroid-family membership. For each individual asteroid, baseline orbital parameters and optional physical/colour parameters are combined into a feature vector, passed through hidden layers, and finally mapped by a Softmax output layer to membership probabilities for each class.}
\label{fig:mlp_structure}
\end{figure*}

Our model was structured as a multi-class classifier where each output neuron corresponds to a known asteroid family, with an additional background class representing unassigned asteroids. Although previous studies have successfully applied a range of ML architectures to asteroid-family problems, including convolutional and encoder-decoder based networks \citep{Alves2025,Carruba2023,Shams2025}, the dataset structure used here does not naturally support such models. In particular, features are purely tabular and non-temporal, and therefore do not benefit from the spatial or sequential feature extraction that convolutional architectures are designed to exploit. We adopted a Multi-Layer Perceptron (MLP) as the most appropriate architecture, better suited to structured numerical input and providing a flexible framework for optimisation. A diagram of network structure is shown in Fig.~\ref{fig:mlp_structure}.

Large-scale benchmarking on generic tabular datasets shows that non-neural ML algorithms such as Random Forest and XGBoost often outperform standard neural networks \citep{Grinsztajn2022, ShwartzZiv2022}. However, the classification task considered here differs fundamentally from such benchmarks. Training labels in this work (i.e. the family membership) are derived from the HCM, embedding physically informed structure directly into the supervised learning problem. Our aim is not to compete with generic tabular classifiers, but to assess whether MLPs can extend beyond the chaining behaviour of the HCM and recover family members not present in existing catalogues. Network performance is evaluated via a physically-informed validation scheme derived from the training framework itself, as described in the next Section.

\subsubsection{Prediction Validation}
\label{Validation}
To quantify ANN agreement with previous family classification labels, predicted outcomes for each family are grouped into true positives ($\mathrm{TP}$), true negatives ($\mathrm{TN}$), false positives ($\mathrm{FP}$), and false negatives ($\mathrm{FN}$) and performance metrics defined as follows:
\begin{equation}
\mbox{Accuracy} = \frac{\mathrm{TP}+\mathrm{TN}}{\mathrm{TP}+\mathrm{FP}+\mathrm{TN}+\mathrm{FN}}
\end{equation}
\begin{equation}
\mbox{Precision} = \frac{\mathrm{TP}}{\mathrm{TP}+\mathrm{FP}}
\end{equation}
\begin{equation}
\mbox{Recall} = \frac{\mathrm{TP}}{\mathrm{TP}+\mathrm{FN}}
\end{equation}
 where ``Accuracy'' measures the overall fraction of correct predictions across the dataset, ``Precision'' the purity of the predicted positive class, and ``Recall'' the fraction of true positive labels successfully recovered by the ANN.
\begin{figure}
    \centering \includegraphics[width=1.1\linewidth]{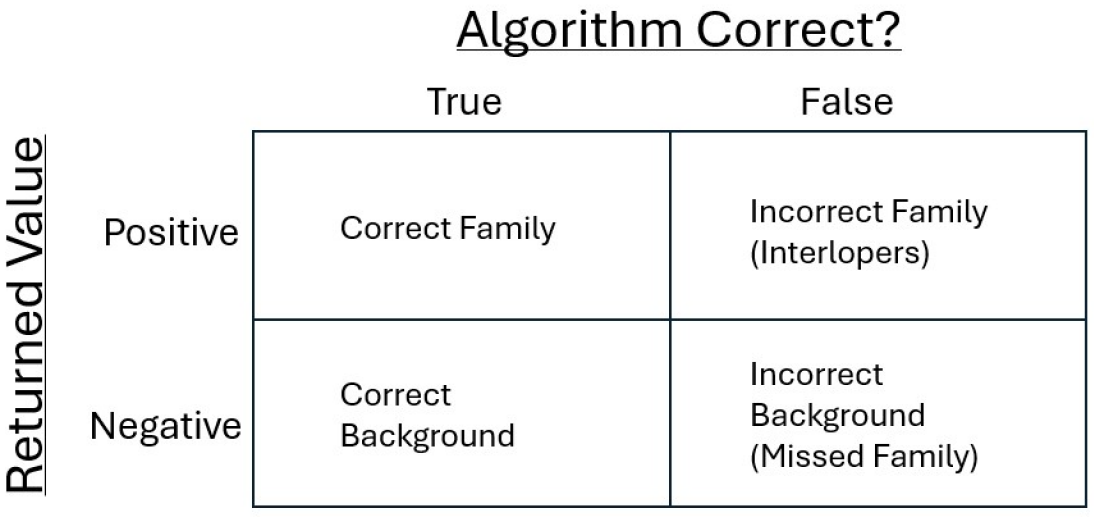}
    \vspace{-9mm}
    \caption{Confusion matrix indicating how ANN predictions on separate populations are labelled \citep{MARSHALLLEE2026116862}. Counts are made for one family at a time, and ``Background'' then stands for every other class, including the other families.} \label{fig:confusionmatrix}
\end{figure}

Figure~\ref{fig:confusionmatrix} illustrates network prediction assignment. Each family is treated in turn as the positive class, and all other classes, including the other families and the background, as negative. For a family $A$, a true positive is recorded when the ANN assigns to $A$ an asteroid that \citet{Nes2015, Nesvorn2024} list in $A$; a false negative when an asteroid listed in $A$ is assigned to another family or to the background; a false positive when the ANN assigns to $A$ an asteroid listed in another family or in the background; and a true negative in all other cases. An asteroid listed in family $A$ but assigned to family $B$ is therefore a false negative for $A$ and a false positive for $B$, and the Recall of family $A$ is the fraction of its catalogue members that the ANN assigns to $A$. We defer the analysis of false negatives, which the ANN effectively treats as interlopers in previous catalogues, to future work.

While desirable, high Accuracy is not a decisive measure of performance. In practice, the true family membership of asteroids is unknown and we expect existing catalogues to be affected by some degree of method-induced misclassification and incompleteness \citep{Parker2008,DurechHanus2023,MARSHALLLEE2026116862}. 
Network Recall as defined here measures recovery of family labels from \citet{Nes2015, Nesvorn2024}, not of the true family population. Since our ANN is trained on these data, the biases inherent in these studies carry over to the training, but are potentially mitigated through the introduction of additional data features (Sec.~\ref{subsec:rdist}). Any such network, even one perfectly trained on a labelled sample, would not reproduce the catalogue exactly when applied to real asteroids, nor is exact reproduction the goal.

\citet{MARSHALLLEE2026116862} showed that, when the HCM is applied to synthetic, i.e. perfectly labelled asteroid families, data points near the family extremities tend to be lost first, favouring recovery of the dense family cores. As a result, labelled training sets are typically characterised by high Precision but reduced Recall. This bias is advantageous for training, as smaller and cleaner datasets are generally preferable to larger, noisier ones \citep{Maier2023}. However, in the present work we choose to prioritise Recall over Precision. Maximising Recall enables the recovery of a larger fraction of the original family population, important for extending existing family catalogues.

\subsubsection{Feature testing}
A goal of this work is to determine, in identifying asteroid family members, whether feature choice can significantly affect a network's ability to separate out families and background objects. To this end we have explored the relationship between network performance and choice of asteroid parameter (or feature), a process known as feature testing. Proper orbital elements $a_p$, $e_p$, $\sin{i_p}$ which we refer to as the ``baseline'' feature set, represent the fundamental parameters that define family membership. Additional features, listed in Table~\ref{tab:parameter_table}, were then introduced to form 127 different feature combinations that were assessed by how they affect separability between family and background.

For comparison between models, the training and validation dataset specific to each feature was drawn from a control population of 17,049 IMB asteroids for which all feature data was available. The prediction dataset was the entire population of asteroids with features available to each network. We compare performance across asteroid families while avoiding domination by the largest groups by adopting a group-averaged evaluation. For a given trained ANN, Recall and Loss are computed independently for each family and the per-family values averaged with equal weights to obtain a single value for that network. Each family therefore contributes equally to the reported performance, regardless of population size, allowing differences between feature sets to be assessed in terms of typical family-level behaviour instead of their performance on populous families.

\subsubsection{Hyperparameter tuning and training}\label{hyperparameter}
For each feature set combination, the network external configuration variables, or hyperparameters, were optimised with the Optuna framework \citep{Akiba2019}. Both network architecture and training settings were varied to assess their influence on performance and generalisation, with search space parameters as follows: number of hidden layers $n_{\mathrm{layers}}$\,$ \in$\,$ \{2,\ldots,6\}$; hidden-layer width (10--200 neurons per layer); dropout fraction $p$ (0.01--0.5); batch size ($32$, $64$, $128$, or $256$); learning rate ($10^{-5}$--$10^{-2}$); activation function (ReLU, Leaky ReLU, or GELU); optimiser (Adam, AdamW, or SGD); validation split ($0.1$--$0.3$); and weight decay ($10^{-8}$--$10^{-3}$).
    
The number of hidden layers controls the overall depth of the network and its ability to represent non-linear relationships. The number of neurons in each hidden layer controls model capacity. Dropout fraction sets the probability that neurons are randomly disabled during training, helping to reduce overfitting. Batch size determines how many samples are processed before each weight update, affecting both training stability and computational efficiency. Learning rate defines the step size during back-propagation. The activation function specifies the non-linear transformation applied by each neuron, while the optimiser defines the algorithm to minimise the Loss function. The validation split defines the fraction of the training sample withheld for validation, providing an independent estimate of generalisation during training. Finally, weight decay penalises large weights, helping to reduce overfitting and training instability.

A set of 100 trial networks were trained for each unique feature set combination and for up to 200 epochs. Early stopping was applied by monitoring validation Loss. Training was halted when improvement fell below a threshold value $\Delta$ set to $10^{-4}$, at which point the model weights were restored from the epoch with the lowest validation Loss.
\begin{figure*}
    \centering \includegraphics[width=0.48\textwidth]{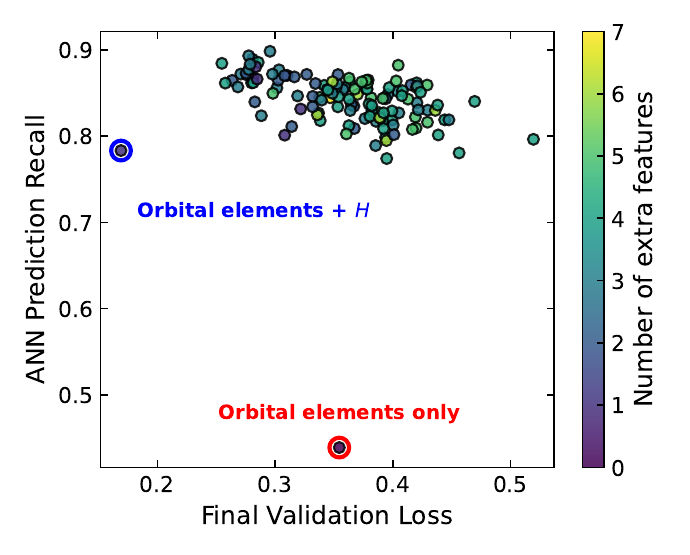}\hspace{-3mm}\includegraphics[width=0.48\textwidth]{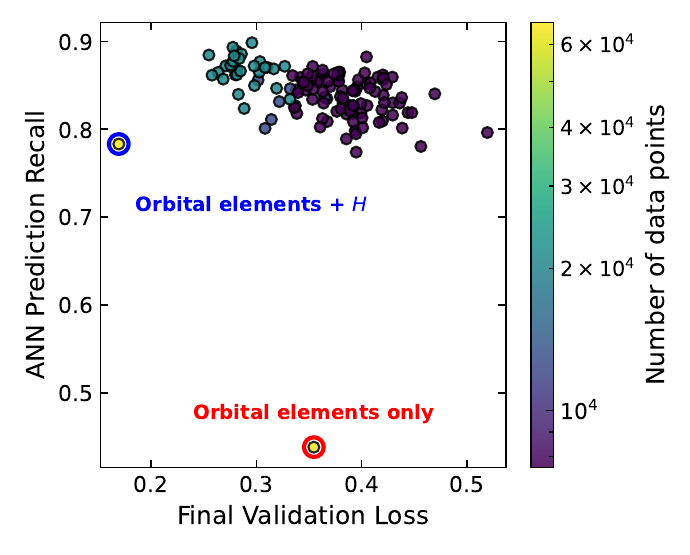}
    \caption{ANN Recall vs Loss for all 127 feature combinations. Colour coding corresponds to number of training features (left) and number of family-labelled asteroids in each network's prediction set (right). Selected feature sets are highlighted and labelled.}
    \label{fig:Recall_Loss_colour_comparison}
\end{figure*}

Across the tuning experiments, activation choice had a strong influence on convergence stability. Both the Gaussian Error Linear Unit (GELU) and Leaky Rectified Linear Unit (LReLU) activation functions produced consistently strong performance. GELU showed marginally better training stability and generalisation in the highest-Recall models, while LReLU achieved comparable results in several top-ranked configurations.
In contrast, standard ReLU activation was prone to poor convergence and Recall. The GELU activation function is defined as
\begin{equation}
\phi_{\mathrm{GELU}}(x) = \frac{x}{2}\!\left[1 + \operatorname{erf}\!\left(\frac{x}{\sqrt{2}}\right)\right],
\end{equation}
while Leaky ReLU is given by
\begin{equation}
\phi_{\mathrm{LReLU}}(x) =
\begin{cases}
x, & x \ge 0, \\
\alpha x, & x < 0,
\end{cases}
\end{equation}
where $\operatorname{erf}$ is the error function and $\alpha$$\ll$$1$ is a small positive constant that controls negative-slope leakage, mitigating the ``dying ReLU'' problem \citep{Lu2020} by allowing non-zero gradients for negative inputs.
While both GELU and LReLU were retained as acceptable activation functions, GELU was adopted as the default choice for final model selection if no clear performance trade-off was observed. Additionally, the best-performing networks consistently employed the AdamW optimiser \citep{Loshchilov2018}, a variant of the Adaptive Moment (Adam) optimiser with decoupled weight decay:
\begin{equation}
\theta_{t+1} = \theta_t - \eta \, \frac{\hat{m}_t}{\sqrt{\hat{v}_t} + \epsilon} - \eta \, \lambda \, \theta_t ,
\end{equation}
where $\theta_t$ are the model parameters at iteration $t$, $\eta$ is the learning rate, $\hat{m}_t$ and $\hat{v}_t$ are bias-corrected first and second moment estimates of the gradient, $\epsilon$ is a small constant for numerical stability, and $\lambda$ is the weight decay coefficient. Consequently, AdamW was adopted for all subsequent network architectures. Finally, the output layer returns a vector of unnormalised logits $\mathbf{z}$, one for each candidate asteroid family, which are converted into a normalised probability distribution using the Softmax function.
This enforces mutual exclusivity between classes, working on the assumption that an asteroid may only belong to one family, even though physical membership may in reality be ambiguous near family boundaries. Training is performed using the categorical cross-entropy (CCE) Loss function:
\begin{equation}
\mathcal{L}_{\mathrm{CCE}} = -\sum_{i=1}^{N} y_i \log\!\left(\frac{e^{z_i}}{\sum_{j=1}^{N} e^{z_j}}\right),
\end{equation}
where $N$ is the number of families, $y_i$ is the target probability for class $i$ (with $\sum_i y_i=1$), and the Softmax normalisation is applied implicitly within the Loss evaluation. When making predictions the largest Softmax output was the predicted class.

\subsubsection{Family-stratified data splitting}
To mitigate class-imbalance bias during training and validation, the dataset was partitioned using family-stratified sampling, as opposed to a purely random split that can under-represent smaller families in the training or validation set or exclude them entirely, leading to unstable validation metrics and biasing training towards the most populous families. Stratification ensures that validation Loss reflects network performance across all families, regardless of size or distribution shape, improving the robustness of early stopping and reducing the risk of overfitting to spectrally homogeneous or numerically dominant families.

Objects were first grouped by family label. For each family, a fraction of objects were randomly assigned to the validation set, based on the validation split hyperparameter, with a minimum of one validation object enforced per family, and the remaining objects allocated to the training set. This ensured that all families contribute consistently to both optimisation and validation.

\subsection{Network stability \label{sec:stability}}

A robust ANN should generate predictions that are independent, or at most weakly dependent, on the training data. To investigate this, feature data were randomly varied to form 1,000 Monte Carlo (MC) realisations of the input features, passed to each trained network with fixed weights. The random variates were drawn from Gaussian distributions with mean $\mu$ the measured value and standard deviation $\sigma$ the measurement error. Proper elements were held fixed at their catalogue values as \citet{Nes2015,Nesvorn2024} provide no per-object uncertainties. For $H$, a fixed $\sigma_H$\,=\,0.25 mag was adopted \citep{Pravec2012} if the catalogue error was not available. The NEOWISE fit error $\sigma_{p_V}$ \citep{neowise2019} was used for the albedo data. For colour data, $\sigma_{a^{\ast}}$ and $\sigma_{(i-z)_{\mathrm{SDSS}}}$ were propagated from the MOC4 magnitude errors \citep{sdss2020} while $\sigma_{S_{\mathrm{Gaia}}}$ and $\sigma_{(i-z)_{\mathrm{Gaia}}}$ were obtained from the slope fit and Gaia DR3 reflectance errors \citep{gaia_paper}. Finally, imputed colours were assigned the standard deviation of their $k=5$ nearest neighbours.

\section{Results}\label{sec: results}
In Secs.~\ref{sec: feature tests}--\ref{sec:ann_intercomparison} we examine how feature choice, training length and measurement uncertainty affect network performance and compare recovered memberships with the HCM-derived catalogues. Sections~\ref{subsec:rdist} and \ref{sec:taxonomy_validation} focus on the family physical properties and the halo outcomes. Catalogue recovery tests establish the conditions under which the ensemble predictions can be trusted, and only then are those predictions used in drawing conclusions.

\subsection{Loss vs Recall} \label{sec: feature tests}
Figure~\ref{fig:Recall_Loss_colour_comparison} shows that Loss and Recall for the 127 feature combinations are inversely correlated, demonstrating that feature choice has a bearing on network performance. The baseline configuration using only orbital elements achieves $\sim$$43\%$ Recall, compared to $>$$75\%$ where at least one additional feature is included in the training. Orbital information alone appears insufficient to robustly separate family and background. While inclusion of additional features improves Recall substantially, continued expansion of feature space yields only marginal gains while increasing model complexity and reducing the number of asteroids available for training.

Most ANNs show 80--90\% Recall across feature space, suggestive of performance saturation once certain non-orbital information is considered. Lowest Loss is recorded for the model trained on $H$ data, but with lower Recall than most other models. 
This quantity is estimated from visible-band observations and does not require knowledge of albedo for its determination. However, when combined with the geometric albedo $p_V$ it provides a proxy for the diameter $D$ via
\begin{equation}
    H = 5 \log_{10} \left( \frac{1329}{D \sqrt{p_V}} \right),
\end{equation}
with $D$ in km \citep{Bowell1989, harris2002}. While $H$ alone does not uniquely encode size, it correlates with physical properties when additional information is available. This feature is available for a substantially larger number of asteroids than colour or spectral measurements and is retained for halo analysis in Sec.~\ref{subsec:rdist}.

\subsubsection{Expert Ensemble networks
\label{sec:mixture_of_experts}}
The apparently complex relationship between feature, or feature combination, and network predictions leads us to introduce a compound set of networks we refer to as ``Expert Ensemble'' (ExE) to replace the individual empirically-ranked models. An ExE utilises the same baseline feature and object identifier sets together with family membership information to create the following eight configurations:
\begin{list}{}{\setlength{\leftmargin}{2.8em}\setlength{\labelwidth}{2.5em}\setlength{\labelsep}{0.3em}}
    \item[(i)] $(a_p, e_p, \sin i_p)$ only; ``baseline'' set
    \item[(ii)] baseline + absolute magnitude $H$
    \item[(iii)] baseline + geometric albedo $p_V$
    \item[(iv)] baseline + $H$ and $p_V$
    \item[(v)] baseline + SDSS colour indices ($a^{\ast}$, $(i-z)_{\mathrm{SDSS}}$)
    \item[(vi)] baseline + Gaia colours ($S_{\mathrm{Gaia}}$, $(i-z)_{\mathrm{Gaia}}$)
    \item[(vii)] baseline + SDSS and Gaia colours
    \item[(viii)] baseline + $p_V$ and all colour indices
\end{list}

ExE details are provided in Table~\ref{tab:feature_test_hyperparams_new} together with the optimised hyperparameters. Each `expert' ANN utilises a distinct physical feature set but retains a common dynamical foundation, allowing direct comparison of how different asteroid properties augment orbital clustering detection. An advantage of this approach over the empirically-ranked networks is that it maximises the number of asteroids seen by the ANNs. %
ExEs are individually reviewed for suitability in ensemble predictions.

\begin{figure*}
    \centering   \includegraphics[width=0.82\textwidth]{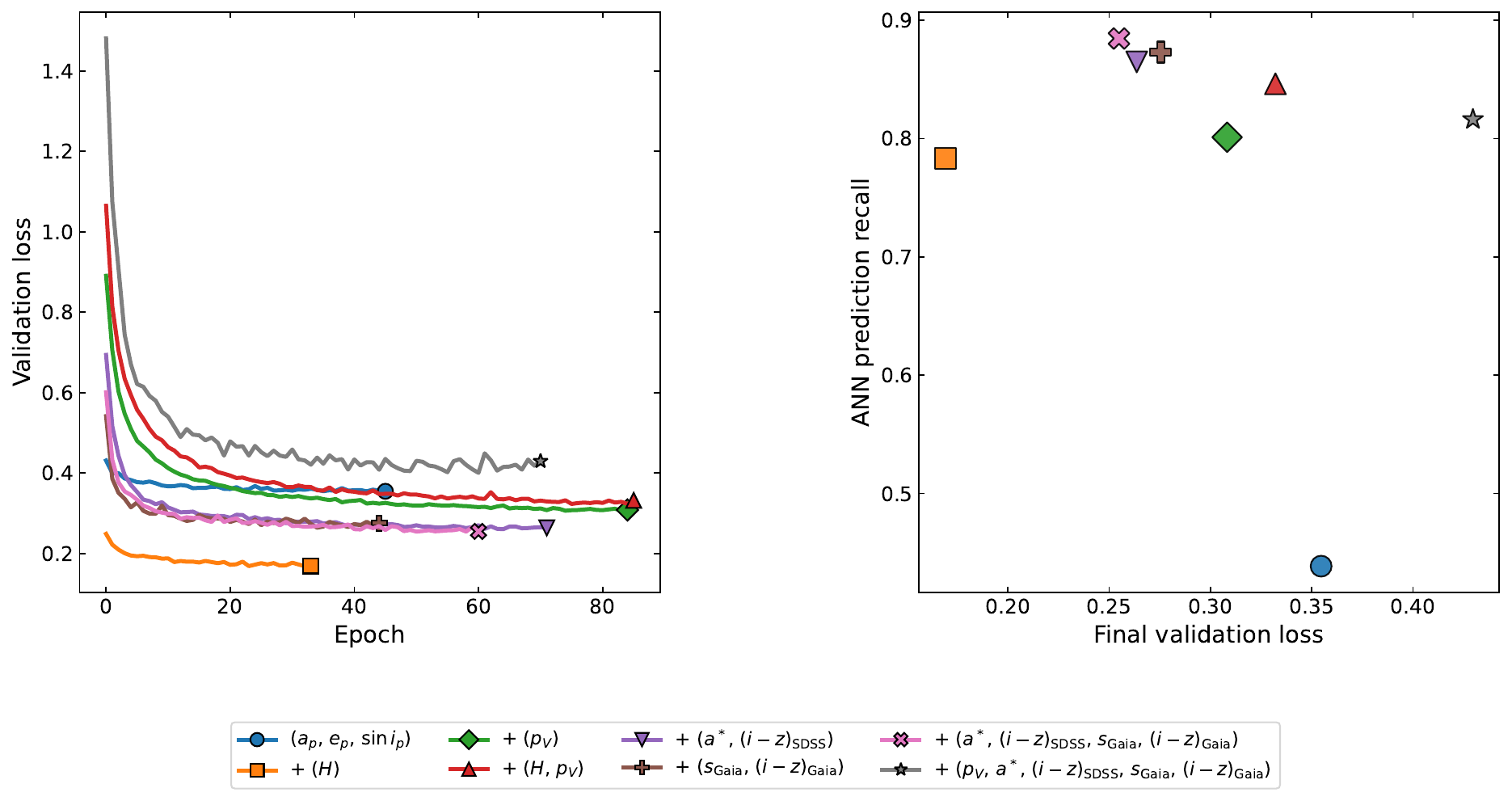}
    \caption{Validation Loss evolution (left) and final Loss-Recall distribution (right) for the Expert Ensemble networks. Each curve shown in the left panel corresponds to a predefined feature configuration. Note the early stopping of models when validation Loss is no longer improving. Recall values shown in the right panel are means across all families. All expert networks include the baseline set.
   }\label{fig:expert_Loss_vs_Recall_combined}
\end{figure*}

Figure~\ref{fig:expert_Loss_vs_Recall_combined} (left panel) shows smooth training Loss evolution across all expert models. Loss-Recall distribution across the ensemble (Fig.~\ref{fig:expert_Loss_vs_Recall_combined}, right panel) shows that most configurations achieve 80--90\% Recall.
Colour feature and mixed-feature models show similar Loss (0.25$-$0.30) and Recall, indicating limited incremental benefit of adding more features. In fact, our most feature-rich model exhibits slow convergence and slightly higher Loss, due to reduced training sample size and feature sparsity.

\subsection{Epoch testing}\label{sec:epoch_testing}
Our initial experiments showed that ExE model behaviour differed systematically between asteroid families. 
This motivated a per-ANN analysis of how Recall depends on training length. Each network configuration was assigned a training depth of between 50 and 500 epochs and, for every family-feature-epoch combination, 20 independent training runs were performed using identical hyperparameters but randomised initial weights, biases, and data shuffling, where new random partitions of the training set were presented in altered orders to the independent networks. Recall per family and per run was computed, with the mean and standard deviation evaluated across the runs. Tested feature sets were the same as in Sec.~\ref{sec:mixture_of_experts} with the addition of the network utilising $(a_p, e_p, \sin i_p) + H, a^{\ast}, S_{\mathrm{Gaia}}$ in Sec.~\ref{sec: feature tests}, as that combination returned the highest mean Recall during feature testing.
\begin{figure*}
\centering  \includegraphics[width=0.88\textwidth]{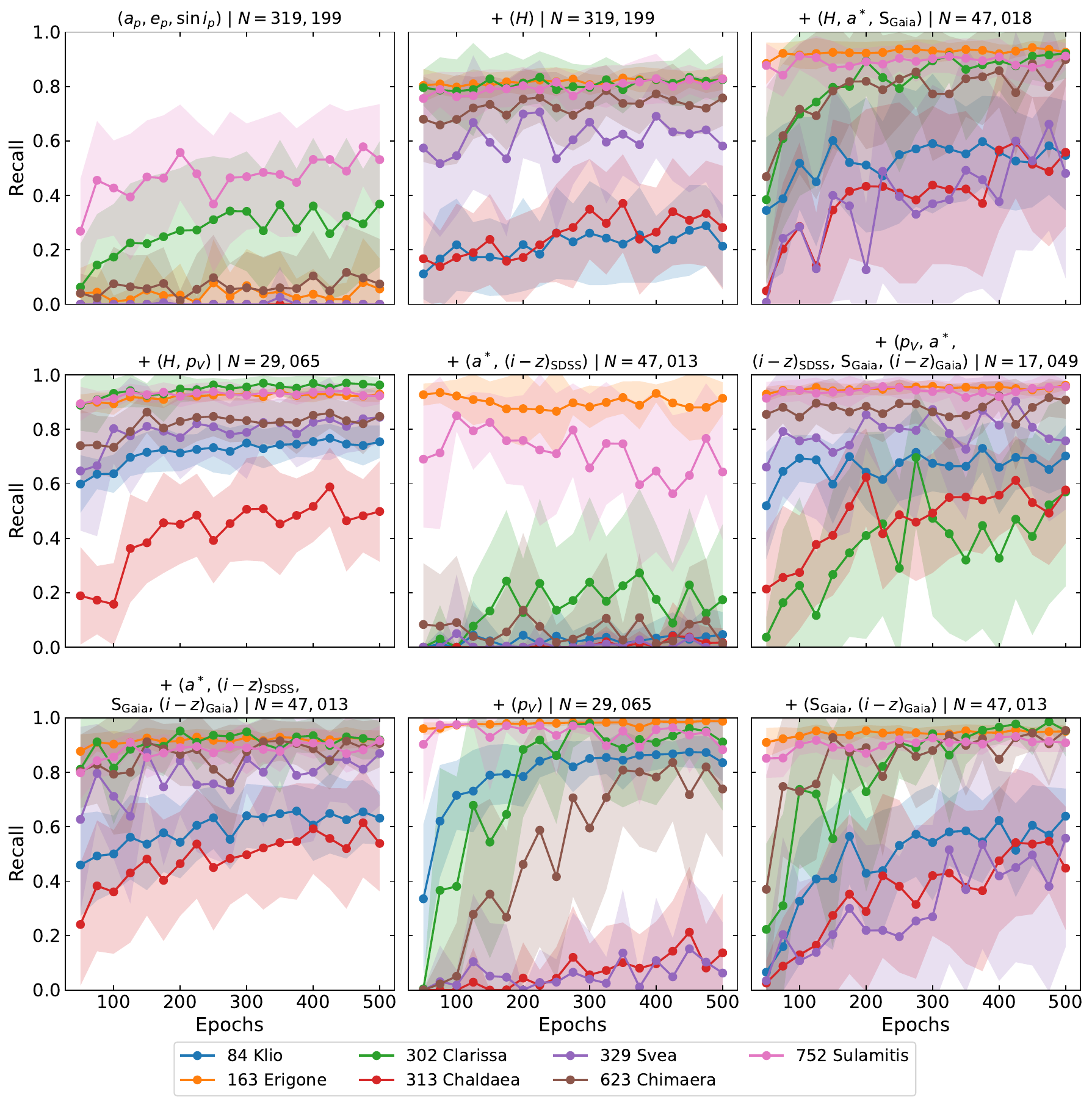}
    \caption{Recall as a function of epoch for the highest Recall models. Shaded areas represent $1\sigma$ variation about the mean for each set of ANNs. }
\label{fig:Recall_vs_epochs_all_features}
\end{figure*}

Figure~\ref{fig:Recall_vs_epochs_all_features} shows Recall vs training length per family. Across all feature sets, Recall typically increases rapidly during the first 150--250 epochs before reaching a plateau where further training updates yield only marginal improvement, primarily in reducing run-to-run variation. Once this is achieved, classification performance is dominated by the intrinsic separability of families in the chosen feature space and not by insufficient training depth.

 Family recovery is generally stable across feature sets and different training lengths. The most robustly recovered families -- 163 Erigone, 302 Clarissa, and 752 Sulamitis -- consistently achieve high ($\gtrsim$0.85) Recall and rapid convergence. The 623 Chimaera and 329 Svea families show moderate (0.6--0.85) Recall but also notable sensitivity to feature choice. Finally, the 84 Klio and 313 Chaldaea families show low Recall across all feature sets and the highest run-to-run variability, requiring longer training lengths to stabilise. These two families are likely the oldest considered in this work (Sec.~\ref{sec:datasets}) and additionally exhibit some orbital overlap (Fig.~\ref{fig:inner_belt_family_cores}). %
The observed reduction in separability and algorithmic robustness likely reflects some combination of these two factors, with greater age in particular leading to a low value of the family density $\bar{\rho}$ through dynamical diffusion. We note here the positive correlation between Recall and $\bar{\rho}$ reported by \citet{MARSHALLLEE2026116862} in applying the HCM algorithm to a synthetic set of Main Belt asteroids.

The ($a_p, e_p, \sin{i_p}$)-only model yields reduced epoch performance across all families. Training an ANN solely with orbital element data appears insufficient to recover the {\it a priori} labelled family set. This apparent shortcoming of the ANN approach is however overcome by the fortuitous availability of feature data such as absolute magnitude, albedo and colour for a large and increasing number of asteroids.
Initial feature combination tests were performed using early stopping and fixed training lengths of approximately 100--200 epochs. The epoch tests show that Recall stability, particularly for Chimaera and Svea, continues to improve after $\sim$300 epochs, while model performance for Klio and Chaldaea remains unstable even at longer training lengths. The observed late stabilisation was therefore not fully captured during the feature testing phase. However, relative ranking of feature-set performance is largely established after 100--150 epochs, and early-stopping is unlikely to significantly bias family recoverability by the feature combinations.

Interestingly, family size plays a relatively minor role in model performance. In \citet{Vujicic2020} Recall was significantly reduced for families with $<$100 members. As our epoch tests show, the introduction of colour information pushes Recall to 90\% or more. Data completeness for a particular feature seems less important than the number of features considered simultaneously. We speculate that the additional features serve to improve Recall by strengthening family-to-family separability. However, reaching high Recall for the smaller families requires training beyond $\sim$400 epochs. Overfitting in network training is often a concern, but here we observe that deeper training enables networks to more effectively identify the families. Therefore early stopping was not used for predictions, and the set of network predictions after 500 epochs of training was adopted for subsequent analysis.

For a unified set of predictions per family-feature combination, we implemented plurality-voting where each of the 20 runs per family and per feature set contributes a label `vote' and final assignments are determined by vote number. In the following Sections we examine and compare outcomes determined by the accumulated votes per feature set, which we refer to as the plurality-voted networks. The ANN feature training pipeline is illustrated in Appendix Table~\ref{tab:workflow_stages}.

\subsection{Network Stability}
{In this work, we use the fraction $s$ of asteroids that returned the same classification as the unrandomised input in our Monte Carlo experiments (Sec.~\ref{sec:stability}) to quantify network stability. A value $s$=1 indicates that every asteroid is assigned the same label as the unrandomised population across the MC realisations.
This quantity was measured for core family, halo, and local background populations, where the background was defined over the maximum spatial extent of each family in $a_p$, $e_p$, $\sin i_p$ space. Mean stability $\langle s \rangle$ is $0.89$--$0.98$ for the family cores, $0.70$--$0.96$ for the halos, and $0.96$--$0.99$ for the background (Table~\ref{tab:mc_stability}). Slightly lower values obtained for halos than the family cores might be caused by the former being located near the decision boundaries of each ANN. Otherwise, the number $N_{\mathrm{halo}}$ of predicted halo asteroids changes by $\pm1$--$3\%$ and family core  Recall by $\pm0.01$--$0.05$ (16th to 84th percentile) over the MC trials. 
}

Average stability $\langle s\rangle$ across the set of families for each network varies by $\lesssim$0.15, counting only families with $>$10 candidates (Table~\ref{tab:mc_stability}).
Stability appears to be more dependent on feature set than on family. Klio and Chaldaea, the two families with the lowest Recall, are no less stable than other families, so their reduced recovery is due to the training data and not output precision. We note the high stability of the $+p_V$ network given that $\sigma_{p_V}$ is comparable to $p_V$ itself for these low-albedo asteroid families, suggesting that measurement noise is ineffective at moving objects across decision thresholds.
Stability among halo candidates with KNN-imputed colours and those with observed colours agrees to $\pm$$0.05$. For the $+a^{\ast}$, $(i-z)_{\mathrm{SDSS}}$ network for instance, it is $0.95$ and $0.96$ respectively while for the $+S_{\mathrm{Gaia}}$, $(i-z)_{\mathrm{Gaia}}$ network we obtain values of 0.91 and 0.88. 
Halos contain imputed colour asteroids in similar proportion to the family cores, $26\%$ against $24\%$ (SDSS) and $70\%$ against $63\%$ (Gaia), suggesting that halo candidates are not preferentially drawn from asteroids with imputed colour data.
\begin{table}
\centering
\caption{Mean stability $\langle s \rangle$ for core family, halo, and background.}
\label{tab:mc_stability}
\begin{tabular}{@{}p{0.28\textwidth}ccc@{}}
\hline
Feature set & $\langle s \rangle_{\mathrm{core}}$ & $\langle s \rangle_{\mathrm{halo}}$ & $\langle s \rangle_{\mathrm{bkg}}$ \\
\hline \noalign{\smallskip}
+$p_V$ & 0.97 & 0.93 & 0.98 \\
+$H$, $p_V$ & 0.94 & 0.84 & 0.97 \\
+$H$ & 0.93 & 0.84 & 0.98 \\
+$a^{\ast}$, $(i-z)_{\mathrm{SDSS}}$ & 0.98 & 0.96 & 0.99 \\
+$S_{\mathrm{Gaia}}$, $(i-z)_{\mathrm{Gaia}}$ & 0.97 & 0.90 & 0.99 \\
+$a^{\ast}$, $(i-z)_{\mathrm{SDSS}}$, $S_{\mathrm{Gaia}}$, $(i-z)_{\mathrm{Gaia}}$ & 0.94 & 0.80 & 0.98 \\
+$H$, $a^{\ast}$, $S_{\mathrm{Gaia}}$ & 0.96 & 0.88 & 0.99 \\
+$p_V$, $a^{\ast}$, $(i-z)_{\mathrm{SDSS}}$, $S_{\mathrm{Gaia}}$, $(i-z)_{\mathrm{Gaia}}$ & 0.89 & 0.70 & 0.96 \\
\hline
\end{tabular}
\vspace{-1mm}
\tablefoot{All feature sets include the baseline orbital element set.}
\end{table}

\subsection{ANNs and the HCM}\label{sec:hcm_comparison}

\citet{MARSHALLLEE2026116862} used kernel density estimation (KDE) to estimate the Recall of a maximum accuracy HCM as a function of family-vs-background number density $\bar{\rho}$ in proper orbit space. Recall for this optimum HCM was found to obey the empirical relationship
\begin{equation}\label{eqnrelden}
\mathrm{Recall}_{\mathrm{HCM}} = -1.0705\, e^{-0.2932\,\bar{\rho}} + 0.9852 \mbox{.}
\end{equation}

 We calculated $\bar{\rho}$ for each family in \citet{Nes2015, Nesvorn2024} using the asteroids considered by the corresponding plurality-voted networks and used Eq.~\ref{eqnrelden} to estimate HCM Recall.
\begin{figure}
    \centering
    \includegraphics[width=0.93\linewidth]{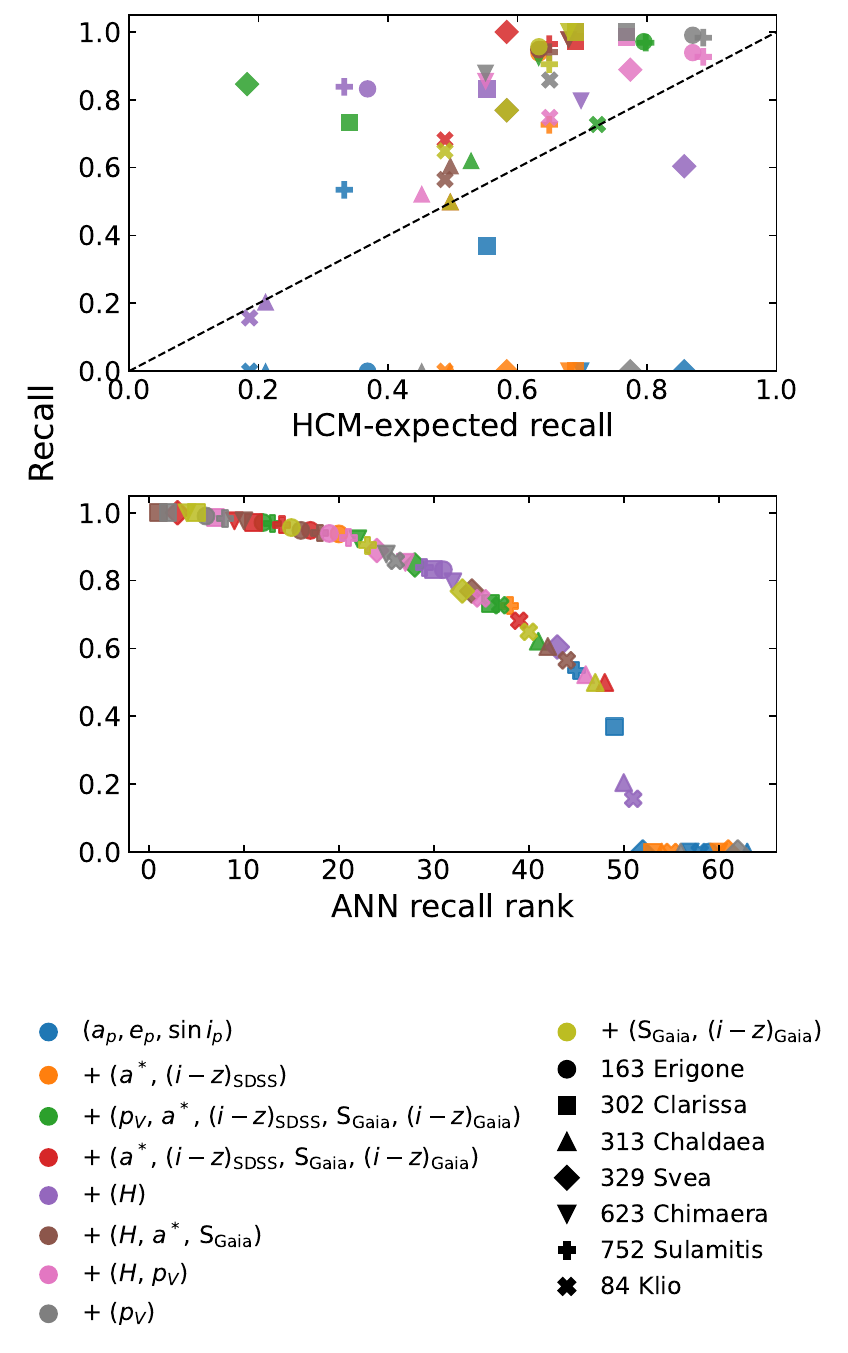}
    \caption{Recall of plurality-voted networks for each family–feature combination.  {\it Top}: ANN Recall relative to the $\bar{\rho}$-based prescription of Eq.~\ref{eqnrelden}. The diagonal line is the locus of equal Recall from the two algorithms. {\it Bottom}: Recall ordered by returned rank and coloured by feature set. Different symbols refer to individual families examined by that network.}
    \label{fig:hcm_vs_ANN_stack}
\end{figure}
As Fig.~\ref{fig:hcm_vs_ANN_stack} top panel shows, most (44/63) family-feature combinations return higher Recall than the optimum HCM, 4 returned similar Recall, and 15 returned lower Recall. Highest Recall was recorded for the ANN trained with $H$, $a^{\ast}$ and $S_{\mathrm{Gaia}}$. An important caveat is that we use this comparison to assess how completely ANNs recover the HCM-obtained families relative to the HCM's expected completeness, not which method is better at determining true membership.

Among remaining feature sets, networks utilising $(i-z)_{\mathrm{SDSS}}$ show the lowest Recall, which we postulate is caused by the absence of strong diagnostic spectral features among C-complex asteroids \citep{2019yCat..36300141M}. We obtain similar results for the $a^{\ast}$ parameter, otherwise shown to be an effective discriminator between S-complex asteroid subclasses \citep{Parker2008}.

The poorest-performing plurality-voted networks exhibit a phenomenon we call ``Recall collapse'', with no family members recovered. In Fig.~\ref{fig:Recall_vs_epochs_all_features},
Recall collapse is consistently observed for the same families and networks, albeit with non-zero average Recall prediction. We speculate that Recall collapse is a symptom of the voting method, where unsuccessful training leads to randomised decisions where networks are more likely to vote for the most populous background class. In a plurality-voting system, these votes would outvote networks that have identified an asteroid as a family member and the final prediction ``collapses'' to zero family members found.

Table~\ref{tab:best_networks_by_Recall} and Fig.~\ref{fig:hcm_vs_ANN_stack} bottom panel illustrate our results for the highest-Recall networks. All families bar 313 Chaldaea show $>$85\% Recall with 98--100\% of labelled family asteroids recovered in 5/7 cases. Family size does not seem a factor in recoverability and an adequately-trained ANN should recover families with at least a few 10s of members. Common among these ANNs are the availability of geometric albedo and/or colour data. Albedo and spectral slope have previously been shown to be effective in picking out C-complex family members against a background rich in S- or X-complex asteroids \citep{DeMeo.et.al2009,Masiero2013,Delbo2023}. For families with $>$100 members, Recall is maximised through the use of albedo data, while colour information appears more effective in maximising Recall for families with $<$100 members. 
\begin{table}
\centering
\caption{Highest Recall ANNs per family ordered by core set size.}
\label{tab:best_networks_by_Recall}
\begin{tabular}{@{}lp{0.15\textwidth}@{}rr@{ }r@{ }r@{}}
\hline
 &  & &  &  & Growth \\
Family & Feature set & Recall & $N_{\mathrm{core}}$ & $N_{\mathrm{halo}}$ &  (\%) \\
\hline \noalign{\smallskip}
163 Erigone & +$p_V$ & 0.990 & 936 & 414 & 44.2 \\
84 Klio & +$p_V$ & 0.858 & 325 & 171 & 52.6 \\
752 Sulamitis & +$p_V$ & 0.983 & 177 & 59 & 33.3 \\
313 Chaldaea &+$p_V$,\,$a^{\ast}$, 
\,$(i-z)_{\mathrm{SDSS}}$, $S_{\mathrm{Gaia}}$, $(i-z)_{\mathrm{Gaia}}$ & 0.621 & 66 & 5 & 7.6 \\
623 Chimaera &+$S_{\mathrm{Gaia}}$, $(i-z)_{\mathrm{Gaia}}$ & 1.000 & 42 & 9 & 21.4 \\
302 Clarissa & +$H$, $a^{\ast}$, $S_{\mathrm{Gaia}}$ & 1.000 & 35 & 2 & 5.7 \\
329 Svea & +$a^{\ast}$, $(i-z)_{\mathrm{SDSS}}$, $S_{\mathrm{Gaia}}$, $(i-z)_{\mathrm{Gaia}}$ & 1.000 & 13 & 2 & 15.4 \\
\hline
\end{tabular}
\vspace{-3mm}
\tablefoot{All feature sets include the baseline orbital element set.}
\end{table}

\subsection{Consistency of predictions}
\label{sec:ann_intercomparison}
\begin{figure*}\includegraphics[width=0.96\textwidth]{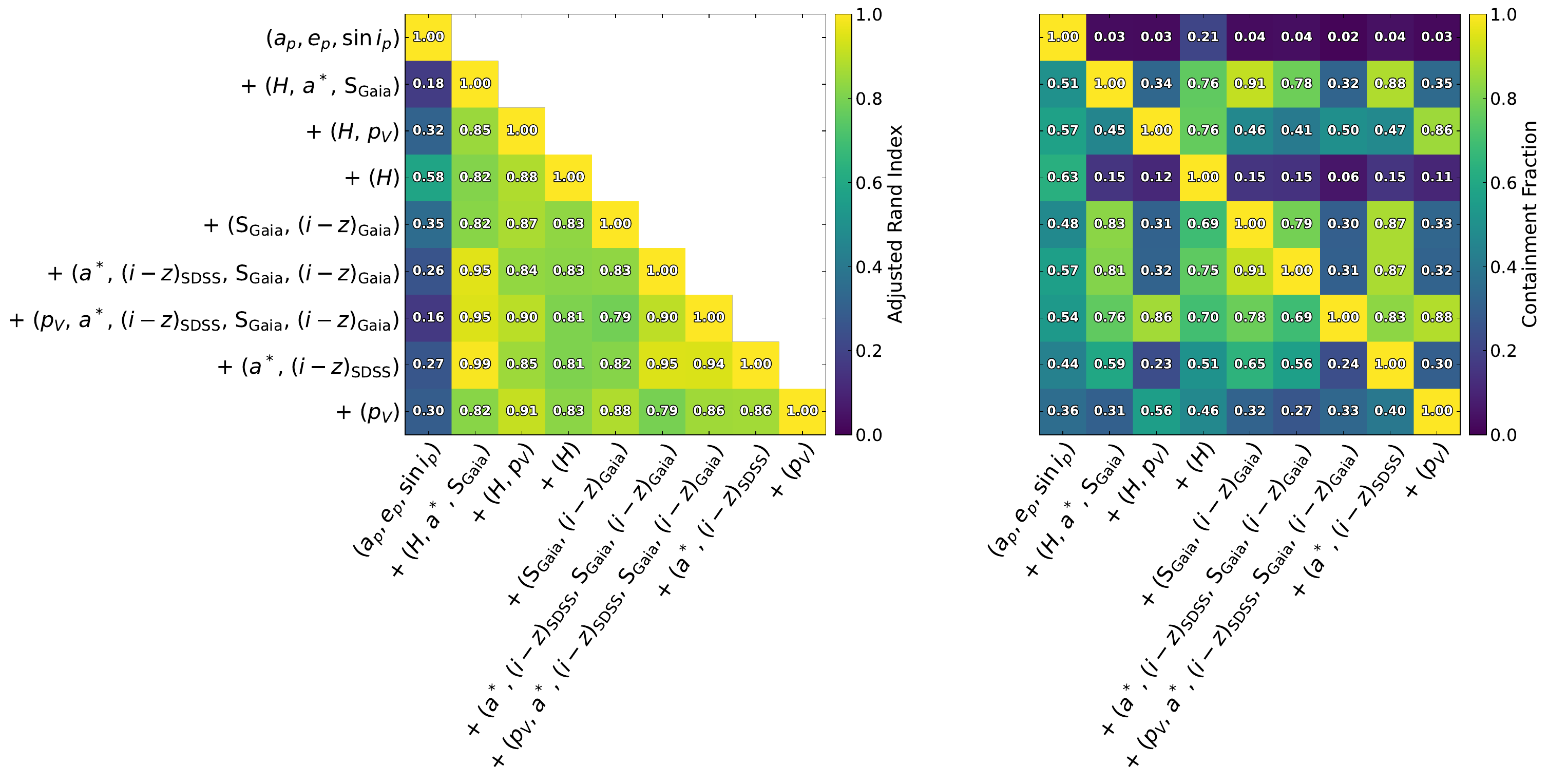}
    \caption{Agreement between the halo candidates for plurality-voted ANNs. Adjusted Rand Index (ARI, left panel)  and Directional Containment (DC, right panel) of halo candidates per network. DC is the fraction of row-network predictions also recovered by the column network. Values near unity indicate that the row set is almost entirely contained within the column set.
}
    \label{fig:ari_grid}
\end{figure*}

We quantify the degree of agreement between models through the Adjusted Rand Index (ARI) \citep[][see Appendix~\ref{sec: ari}]{Rand1971, Hubert1985} metric, modified to allow comparison relative to randomised decisions. An ARI value of 0 indicates agreement consistent with random assignment, while a value of 1 corresponds to identical sets of predictions. Figure~\ref{fig:ari_grid} left panel shows better agreement (ARI$\gtrsim$0.8) than expected from random assignment. %
On the other hand, predictions from the $(a_p, e_p, \sin i_p)$-trained ANN differ significantly from other networks (ARI=0.16--0.58).

Figure~\ref{fig:ari_grid}, right panel illustrates directional containment between predictions. Values of unity or zero indicate perfect agreement in halo assignments or no common assignments between networks.
The orbit-trained ANN yields low (typically\,$\lesssim$0.05) containment while
many of the networks trained on multi-variate data show high ($\gtrsim$0.8) containment, consistent with the high ARI values. Networks incorporating colour, slope, albedo and/or absolute magnitude information appear to converge on a mutually-consistent population of candidate halo member assignments.

\subsection{Halo Analysis}\label{subsec:rdist}
Asteroids classified by the ANNs as family members but not listed in the family catalogues of \citet{Nes2015, Nesvorn2024} represent candidate halo asteroids for the families. It is important here to note that the \citet{Nes2015} family sets were not added upon by \citet{Nesvorn2024}. Therefore, our predicted candidate halo asteroids can be either (i) asteroids originally available to \citet{Nes2015} and classified by those authors as background objects, or (ii) objects made available for family classification post-\citet{Nes2015}. Since \citet{Nesvorn2024} recomputed the proper elements but retained the \citet{Nes2015} family membership labels, the two categories differ only in whether an object was available to the 2015 study. We therefore treat both cases as ANN-selected candidate halo members. Of the 1,206 unique halo candidates identified across all networks, 658 were in the proper-element input list used by \citet{Nes2015} and were therefore not assigned to the family by the 2015 HCM analysis. The remaining 548 were not available to that study, 359 of them because they were numbered after that list was compiled.

The ratio $r$\,=\,$N_{\mathrm{halo}}/N_{\mathrm{core}}$ encapsulates family growth with mean, and standard deviation per training feature set as follows:
\begin{itemize}
\item $H$: $12.3 \pm 2.7\%$  (9 -- 15\%)
\item $p_V$: $29.2 \pm 19.4\%$ (0 -- 44\%)
\item $a^{\ast}$, $(i-z)_{\mathrm{SDSS}}$: $8.2 \pm 11.7\%$   (0 -- 20\%)
\item $S_{\mathrm{Gaia}}$, $(i-z)_{\mathrm{Gaia}}$: $17.4 \pm 7.3\%$  (9 -- 21\%)
\item $H$, $p_V$: $15.4 \pm 6.7\%$ (10--22\%)
\item $H$, $a^{\ast}$, $S_{\mathrm{Gaia}}$: $12.5 \pm 7.6\%$  (6--19\%)
\item $a^{\ast}$, $(i-z)_{\mathrm{SDSS}}$, $S_{\mathrm{Gaia}}$, $(i-z)_{\mathrm{Gaia}}$: $9.3 \pm 4.9\%$  (6--15\%)
\item $p_V$, $a^{\ast}$, $(i-z)_{\mathrm{SDSS}}$, $S_{\mathrm{Gaia}}$, $(i-z)_{\mathrm{Gaia}}$: $9.5 \pm 7.7\%$ (0--13\%)
\end{itemize}
where values in brackets span the corresponding range across all families, excluding the highest and lowest value. If candidate halo asteroids are true family members, their properties should be at least consistent with those of the core family members that the ANNs and HCM agree on. In the following we compare the properties of halo and core populations. Complete halo diagnostics per family per network are provided in Appendix Table~\ref{tab:halo_diagnostics}.

\subsubsection{Albedo}\label{sec:albedo}
The C-complex families examined here have geometric albedos $\lesssim$0.1 \citep{Delbo2017,Delbo2019}. Halo candidate asteroids with similar albedos are more likely to be associated with the family than with higher-albedo populations at the same orbital location. This makes a comparison of albedo distributions among core, halo, and background a meaningful reality check for the halos.

We calculate the offset in median albedo between family halo and either family core or non-family background populations as
\begin{equation}
    \Delta \tilde{p}_{V,h-c/b}
    =
    \tilde{p}_{V,\mathrm{halo}}
    -
    \tilde{p}_{V,\mathrm{core}/\mathrm{background}}
\end{equation}
where a tilde ($\sim$) indicates the median. Uncertainties are estimated from bootstrap resampling \citep{Efron1994,Davison1997} and compared populations are resampled independently with replacement to preserve sample size. Offsets are then recomputed for each bootstrap realisation as
\begin{equation}
    \Delta \tilde{p}_{V,h-c/b}^{*}
    =
    \tilde{p}_{V,\mathrm{halo}}^{*}
    -
    \tilde{p}_{V, \mathrm{core}/\mathrm{background}}^{*}
\end{equation}
where the asterisk ($\ast$) denotes a value from bootstrap resampling. The process is repeated 5,000 times to produce a distribution of offsets, and the 2.5th and 97.5th percentiles of the ordered values used to define the 95\% confidence interval. For this exercise, we also demarcate an $a_p$-$e_p$-$\sin i_p$ domain around halos where asteroids not classified as either family core or family halo form the local background population. We find (Table~\ref{tab:albedo_family_medians}) that candidate halo populations have similar albedos to the labelled core members across the different family and feature sets,
but substantially darker than local background asteroids.
Asteroid albedos for the predicted halos are therefore statistically similar to family core albedos but distinct from background object albedos.

\begin{figure*}
    \centering
    \includegraphics[width=0.90\textwidth]{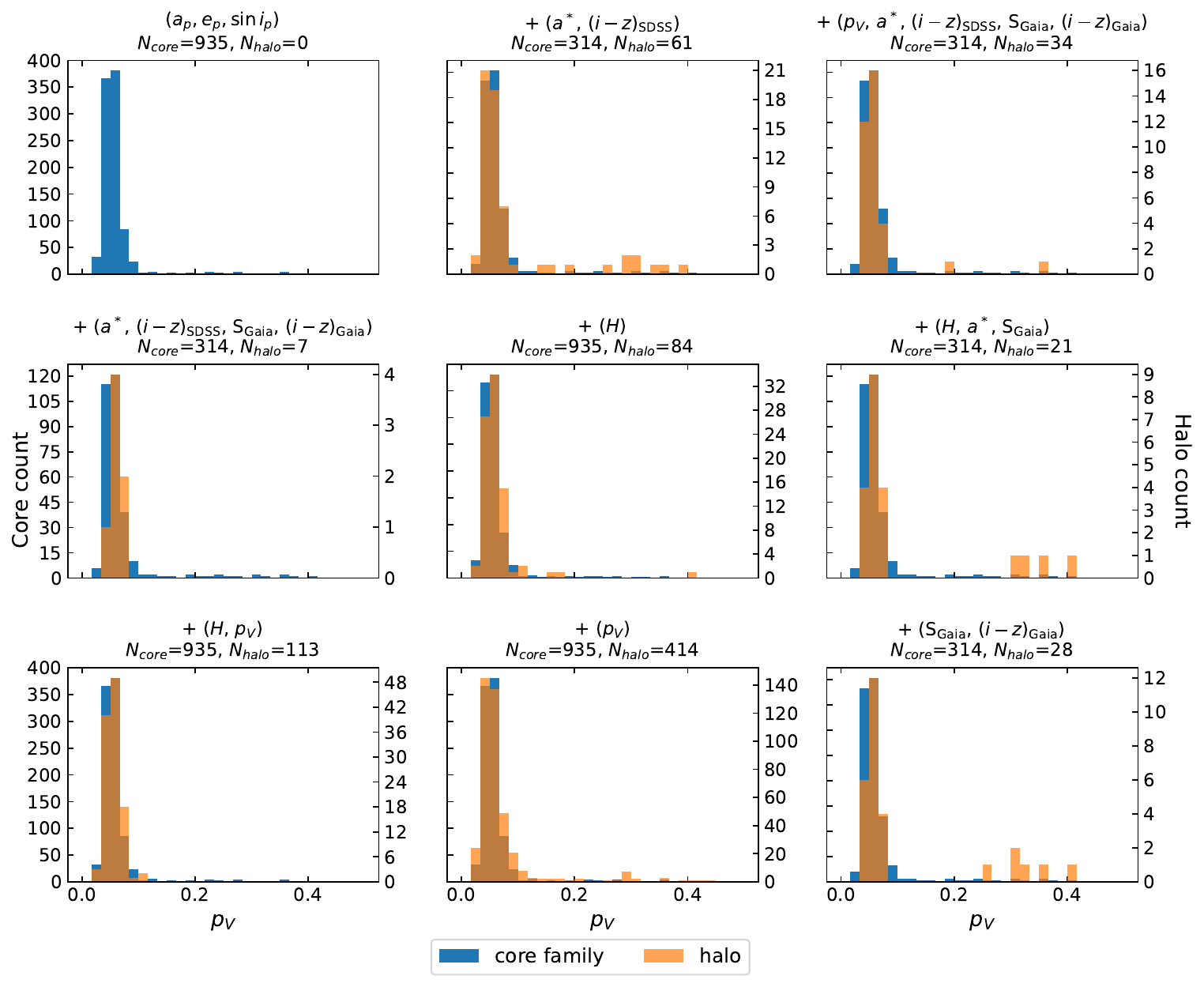}
    \caption{Albedo distributions of Erigone core and halo asteroids. Each panel corresponds to a specific ANN training configuration as indicated.
    }
    \label{fig:erigone_pv_density}
\end{figure*}

\citet{Delbo2017} noted that $\sim$90\% of C-complex inner Main Belt asteroids have $p_{V}$$<$0.12.  In Table~\ref{tab:albedo_family_medians} we list the fractions $f_\mathrm{c}$ and $f_\mathrm{h}$ of core and halo asteroids with $p_{V}$$>$0.12, finding that such asteroids are similarly rare, except for Sulamitis. For the Erigone family (Fig.~\ref{fig:erigone_pv_density}), high-albedo halo candidates comprise on average $\sim$9\% of the total across all feature sets and
up to 21\% (6/28 objects) for the ($S_{\mathrm{Gaia}}$, $(i-z)_{\mathrm{Gaia}}$)-trained network. The orbital element-only model produces no halo candidates for Erigone and very few for the other families, whereas most ANNs %
predict halo populations with $p_V$ values similar to those of core family asteroids. Agreement is also evident for ANNs not trained on $p_V$, indicating that predicted halos are not obtained solely by explicit albedo selection.
\begin{table*}
\centering
\caption{Albedo diagnostics by family, aggregated over feature sets.}
\label{tab:albedo_family_medians}
\begin{tabular}{l c c c c c c}
\hline
Family & $\tilde{p}_{V,\mathrm{c}}$ & $\tilde{p}_{V,\mathrm{h}}$ & $\Delta\tilde{p}_{V,\mathrm{h-c}}$ & $\Delta\tilde{p}_{V,\mathrm{h-b}}$ & $f_{\mathrm{c}}$ & $f_{\mathrm{h}}$ \\
\hline  \noalign{\smallskip}
163 Erigone & $0.054\pm 0.001$ & $0.055\pm 0.003$ & $0.002\pm 0.003$ & $-0.169\pm 0.006$ & $0.044^{+0.008}_{-0.007}$ & $0.080^{+0.015}_{-0.013}$ \\
84 Klio & $0.063\pm 0.001$ & $0.066\pm 0.014$ & $0.003\pm 0.014$ & $-0.120\pm 0.014$ & $0.025^{+0.012}_{-0.008}$ & $0.070^{+0.024}_{-0.019}$ \\
752 Sulamitis & $0.052\pm 0.002$ & $0.064\pm 0.016$ & $0.012\pm 0.016$ & $-0.187\pm 0.017$ & $0.023^{+0.018}_{-0.011}$ & $0.152^{+0.058}_{-0.045}$ \\
313 Chaldaea & $0.068\pm 0.003$ & $0.058\pm 0.020$ & $-0.010\pm 0.020$ & $-0.043\pm 0.020$ & $0.015^{+0.020}_{-0.010}$ & $0.043^{+0.093}_{-0.036}$ \\
623 Chimaera & $0.052\pm 0.002$ & $0.059\pm 0.020$ & $0.007\pm 0.021$ & $-0.069\pm 0.025$ & $0.085^{+0.043}_{-0.031}$ & $0.098^{+0.070}_{-0.046}$ \\
302 Clarissa & $0.049\pm 0.005$ & $0.049\pm 0.007$ & $0.000\pm 0.010$ & $-0.019\pm 0.009$ & $<0.027$ & $0.083^{+0.100}_{-0.054}$ \\
329 Svea & $0.052\pm 0.005$ & $0.045\pm 0.010$ & $-0.007\pm 0.011$ & $-0.137\pm 0.045$ & $0.028^{+0.061}_{-0.023}$ & $<0.185$ \\
\hline
\end{tabular}
\tablefoot{Median-albedo and offset uncertainties are obtained by bootstrap resampling. $f_\mathrm{c}$ and $f_\mathrm{h}$ are the fractions of core and halo asteroids with $p_V$$>$0.12, computed from unique objects (a halo candidate selected by several networks is counted once), with 68\% Clopper--Pearson binomial intervals \citep{CLOPPER1934}. Upper limits are given for zero detections.}
\end{table*}
\subsubsection{Absolute magnitude--orbit distributions}
\begin{figure*}
    \centering
    \includegraphics[width=0.92\textwidth]{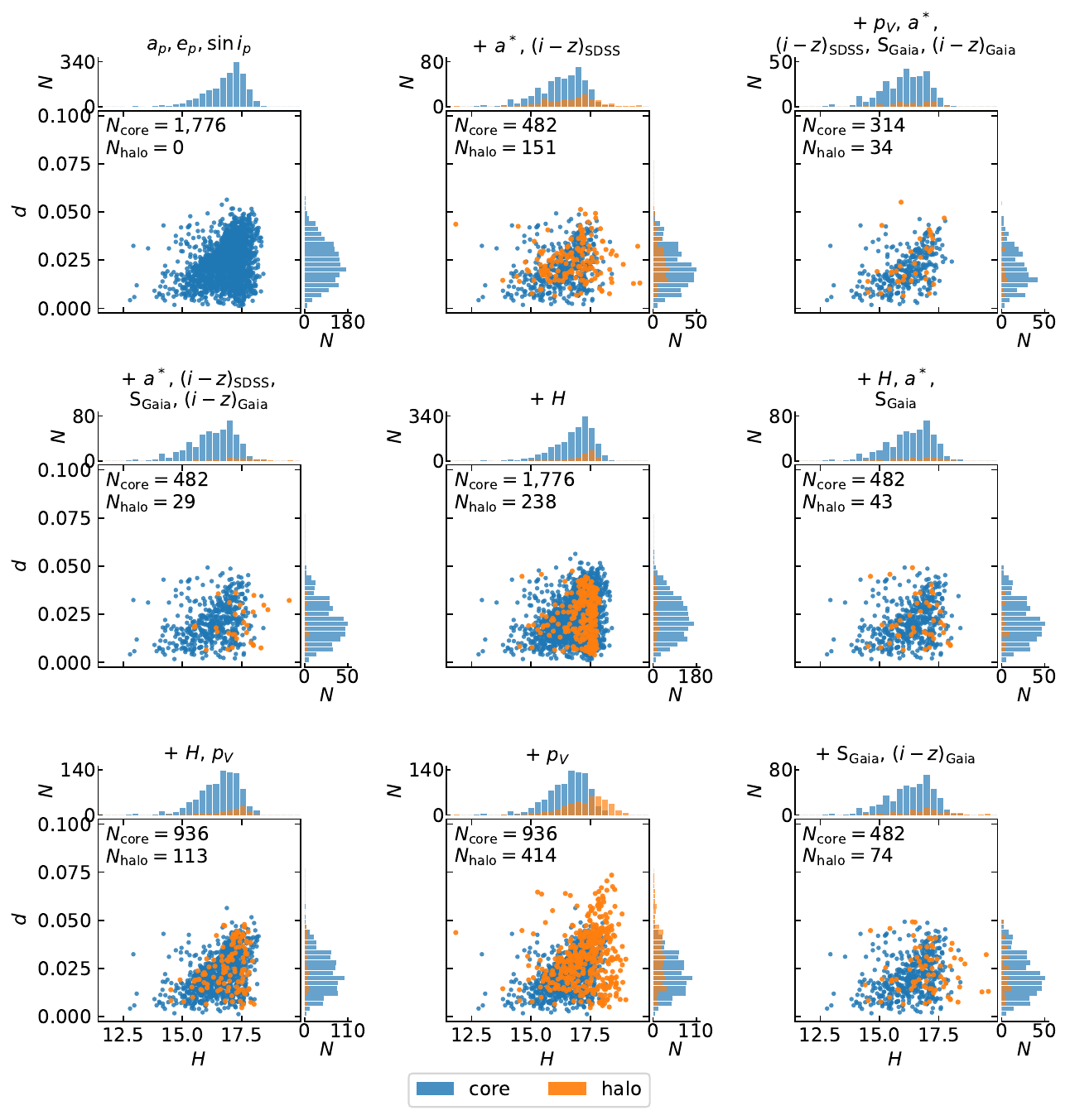}
    \caption{
Distributions of distance $d$ (Eq.~\ref{eq:distance}) and absolute magnitude $H$ for Erigone family core (blue points) and ANN-predicted family halo asteroids (amber points) across the tested feature sets. Histograms above and to the right of each panel show the core and halo marginal distributions in $H$ and $d$ respectively, where $N$ is the number of asteroids per bin.}
 \label{fig:HvsD}
\end{figure*}

It is of interest to examine the orbit and size distributions of halo and family core asteroids. For this purpose, we introduce the Euclidean orbital distance
\begin{equation}
\label{eq:distance}
d= \sqrt{(\Delta a)^2 + (\Delta e)^2 + (\Delta \sin i)^2}
\end{equation}
where the prefix $\Delta$ denotes a difference between family member and parent body. Figure~\ref{fig:HvsD} %
shows halo $d$-$H$ distribution (amber points) for the Erigone family superimposed on the core population (blue points). For ANNs trained on three or more features and small $N_{\mathrm{halo}}$, network-to-network variation in the $d$ and $H$ distributions is at least partially attributable to counting statistics. 

Notable differences are also observed among ANNs trained with $p_V$ or $H$ data that yield sizeable candidate halo populations.
Population $d$-means for the $p_V$-halo (0.031$\pm$0.014) are somewhat higher than the $H$-halo (0.024$\pm$0.011) and the respective family core set (0.022$\pm$0.010). The absolute magnitudes show a similar trend ($p_V$-halo: $\langle H\rangle$=17.30$\pm$0.94; $H$-halo: $\langle H\rangle$=17.14$\pm$0.65; family core: $\langle H\rangle$=16.54$\pm$0.87) but with lower statistical confidence. The culprit for the differences may be the distribution tails of objects with $H$$\gtrsim$$18$ and $d$$\gtrsim$$0.05$ (bottom middle panel of Fig.~\ref{fig:HvsD}). High-$H$ halo candidate asteroids are also identified by those ANNs trained with SDSS and Gaia colour data (top middle and bottom right panels respectively). Halo candidates from the $H$-trained ANN (centre middle panel) show a relatively narrow $H$ distribution peaking at $\sim$17.5, slightly fainter ($\Delta H$$\sim$0.3) than the core and no halo candidates fainter than $H$$\sim$$18$. Interestingly, neither this feature nor the high-$d$ and high-$H$ tails in the $p_{V}$-halo are present when both $H$ and $p_V$ data are used to train the network (bottom left panel).

We speculate that the narrow $H$ distribution of $H$-halo asteroids reflects the higher observational completeness in the asteroid data relative to the family core set used to train the network. The lack of faint core asteroids is `learned' by the network and, when applied to more observationally complete data, favours identification of halo candidates with $H$ between the differing completeness magnitudes of the two sets.

The observed large difference between the $H$ distributions of faint $H$-halo and $p_{V}$-halo candidates in Figure~\ref{fig:HvsD} suggests that the estimated fraction $r$ of halo vs core asteroids for these two networks provides upper and
lower bounds on the true fraction, if 17.4$\lesssim$$H$$\lesssim$17.7 halo
asteroids are observationally complete.
Consistent with that conclusion, we find that ANNs trained on either Gaia or SDSS colour data yield family $r$ values bracketed by the $H$-halo and $p_{V}$-halo values for families with halo populations of several tens of objects or more (Erigone, Klio, Sulamitis) (Appendix Table~\ref{tab:halo_diagnostics}). One exception is the low $r$ value for the Sulamitis Gaia-halo, however that set consists of only 9 objects.

The $p_V$-trained networks recover halo candidates at slightly larger orbital distances than networks not trained on $p_V$.
Despite this, networks trained with and without $p_V$ data appear to select halo candidates with similar absolute magnitude.

\subsection{Taxonomy-informed validation}\label{sec:taxonomy_validation}ANN outcomes were independently validated against: the Gaia DR3 taxonomic catalogue \citep{delbo2026}; the Dark Energy Survey (DES) observed asteroids \citep{10.1093/mnras/stad3466}; asteroids classified in the taxonomy of \citet{Mahlke2022}; the PRIMitive Asteroids Spectroscopic Survey Library (PRIMASS-L) spectral database of low-albedo family asteroids \citep{2019yCat..36300141M}, including Bus-DeMeo classification; and the taxonomic data compilation at the Planetary Data System (PDS) \citep{DeMeo.et.al2009,Neese2017}. Each family was separated into core, halo and background and the abundances of similarly-classed objects within these populations compared to each other. To maximise feature independence, the $+H$, $+p_V$ and $+(H, p_V)$ ANNs were validated against the taxonomic information, while predictions from ANNs trained on SDSS and/or Gaia colours were vetted by geometric albedo. ANNs trained on both colour and $p_V$ were excluded from the validation.

\citet{10.1093/mnras/stad3466} define a C-complex composed of B, C, X and D taxonomic types. We select the same four classes from the Gaia DR3 classification of \citet{delbo2026}, and treat both groupings as survey-specific proxies for primitive composition; in this section we refer to these asteroids as primitive. We compare the fractions of such asteroids in \citet{delbo2026} and in the catalogue of \citet{10.1093/mnras/stad3466}. Asteroids were matched by number or provisional designation. DES high-quality labels were used where available and the machine-learning labels otherwise. Gaia DR3 classes were used only for spectra with $S/N$$\ge$$20$, as recommended by \citet{delbo2026}. For the albedo data, we count the number of asteroids above and below\,$p_V$$=$$0.12$. The PRIMASS-L, PDS, and \citet{Mahlke2022} databases were reserved for individual object tests described at the end of the Section. Comparisons to the background were measured using enrichment ratios, defined as the primitive fraction of the halo (or core) divided by that of the local background. For each network, counts were summed over all families before computing the fractions, and the ratios quoted below are unweighted means over the networks used in each test. A candidate selected by more than one network is counted once in each.

We find (Appendix Table~\ref{tab:halo_validation}) that candidate halo populations are consistently primitive and of lower albedo than background asteroids. When tested against the DES, Gaia DR3 catalogues and the albedo data, halo candidates are respectively $1.8\times$, $1.8\times$ and $2.1\times$ more likely to be primitive than the local background, compared to $1.8\times$, $2.4\times$ and $2.4\times$ for the core family. As each test uses its own proxy, these factors compare halo and background within a test and not between tests. 
Of $970$ unique halo candidates, $86$ are taxonomically classified with $19$ of those non-primitive. Of the $19$, $8$ are picked only by the $+H$ ANN and another $4$ only by the $+p_V$ ANN. Applying an albedo filter of $p_V$$<$$0.12$ removes $15$ of the $19$ interlopers while retaining all primitive candidates with measured albedo.

A notable case of mis-assignment is the 2328 Robeson family embedded within the 84 Klio family \citep{Nesvorn2024}. Of $209$ Robeson
family asteroids, only $11$ have a measured albedo and only $5$ measured colours. ANNs trained on these features assign its members to Klio instead. The $+H$ network is trained on all $209$ family asteroids and assigns $208$ of them to the Robeson family. As these two families are compositionally indistinguishable,
reassignment does not affect the results in Appendix Table~\ref{tab:halo_validation}, but it serves to illustrate that a family represented by $\lesssim$$10$ objects in a given feature set is effectively invisible to networks trained on that feature.

\section{Conclusions} \label{sec: conclusions}
This paper investigated the application of Neural Networks on the classification of Main Belt asteroids into dynamical families, focusing on relatively compact families of low-albedo asteroids with semi-major axis between 2.1 and 2.5 au. We presented a data pipeline that collates feature information for ANN training to make meaningful predictions of family membership. We additionally examine network instability, selection of feature sets, and ensemble predictions. We find that introducing too many features into one network degrades performance, and we suggest creating a group of networks -- the so-called expert ensemble or ExE -- focusing on specific feature subsets.

ANNs trained on both orbital and non-orbital data consistently demonstrate high Recall of family labels. Though vital in distinguishing between families of similar physical properties, ANNs trained on orbital data alone are prone to Recall collapse. ANNs are also shown to extend object classification to the candidate family halo populations. For ANNs showing $\gtrsim$80\% Recall across families and feature sets considered here, halos typically amount to 5--50\% of core family size. The 84 Klio and 313 Chaldaea cases show moderately reduced Recall compared to other families,
which we attribute to orbital distribution overlap and the significant orbital dispersion in these older families.

Finally, independent validation of halo candidates with taxonomic data shows they are\,$\sim$$2\times$ more likely to be primitive than local background asteroids. We infer that a population of primitive asteroids close to a primitive family is consistent with a genetic association with the family, although common origin cannot be established for individual candidates. Where taxonomic class or albedo were available, halo candidates are statistically more primitive and dark than the background for most networks.

\subsection{Future Work}
We expect the use of neural networks for asteroid family classification to continue and to increase in coming years. In the meantime, this investigation has highlighted a number of issues listed below for consideration by the community.

\subsubsection{Vote aggregation}
Recall collapse observed in multi-run plurality voting may be mitigated by quantification of training quality in ways other than pure Loss. Additionally, weighted voting and vote aggregation techniques should be developed to allow the predictions of fewer but more confident networks to prevail without vote suppression.

\subsubsection{Towards a true Mixture of Experts system}
The strong dependence of family recovery on feature selection motivates the adoption of ensemble-based classification strategies. Since different feature sets preferentially identify different family and halo populations, combining predictions from multiple models offers a way to integrate complementary physical information. In a Mixture of Experts ensemble, each network is applied only to objects with available data for the desired features.  A gating network could assign
weights to the experts and combine their class probabilities into a single prediction. This approach enables unified classification over a significantly larger fraction of the asteroid population.

\subsubsection{ANN-driven construction of family catalogues}
Implementation of collaborative voting across ANNs trained on different feature sets would allow each expert network to cast a weighted vote towards a collective set of predictions to form a new family catalogue. This catalogue can also take advantage of probabilistic classification of membership enabling {\it a posteriori} appraisal of ambiguous cases.
This approach may also aid identification of family members associated with differentiated parent bodies, where individual asteroid fragments may have properties that differ from those of the parent or from the bulk of the family. An intuitive multi-dimensional point-cloud visualisation tool would be especially valuable in this context. We have begun implementing the immersive Data Visualisation Interactive Explorer (iDaVIE) software \citep{Jarrett2024, Sivitilli2026} to investigate ANN probability structure in virtual reality. In particular, mapping rendering parameters to physical quantities and to classification outcomes, such as those represented in the confusion matrix of Fig.~\ref{fig:confusionmatrix}, may provide a practical route for flagging ambiguous family assignments and guiding follow-up analysis.

\subsubsection{Data Optimisation}
ANNs trained with HCM-obtained family membership labels instead of the true (but unknown) labels would carry through any biases inherent to that method. For instance, interlopers classified as family members owing to their orbital location may be seen by a network as legitimate family asteroids. An alternative and potentially more robust approach would be to filter the catalogue family labels, for example by albedo or colour, before using them for training. Another option would be to produce a catalogue of synthetic families to train the network. These alternative training sets would allow ANNs to learn on better-informed examples of asteroid families.

\begin{acknowledgements}
Astronomical Research at the Armagh Observatory and Planetarium is grant-aided by the Northern Ireland Department for Communities (DfC). Part of the work described in this paper was funded by a Leverhulme Trust Research Project Grant. This research has made use of data and/or services provided by the International Astronomical Union's Minor Planet Center. 

This publication makes use of data products from the Near-Earth Object Wide-field Infrared Survey Explorer (NEOWISE), which is a joint project of the Jet Propulsion Laboratory/California Institute of Technology and the University of California, Los Angeles. NEOWISE is funded by the National Aeronautics and Space Administration. 

This work makes use of data from the European Space Agency (ESA) mission Gaia, processed by the Gaia Data Processing and Analysis Consortium (DPAC). Funding for the DPAC has been provided by national institutions, in particular the institutions participating in the Gaia Multilateral Agreement. 

Funding for the Sloan Digital Sky Survey V has been provided by the Alfred P. Sloan Foundation, the Heising-Simons Foundation, the National Science Foundation, and Participating Institutions. SDSS acknowledges support and resources from the Center for High-Performance Computing at the University of Utah. SDSS telescopes are located at Apache Point Observatory, funded by the Astrophysical Research Consortium (ARC) and operated by New Mexico State University, and at Las Campanas Observatory, operated by the Carnegie Institution for Science. The SDSS web site is \url{www.sdss.org}. SDSS is managed by the ARC for the Participating Institutions of the SDSS Collaboration, including the Carnegie Institution for Science, Chilean National Time Allocation Committee (CNTAC) ratified researchers, Caltech, the Gotham Participation Group, Harvard University, Heidelberg University, The Flatiron Institute, The Johns Hopkins University, L'Ecole polytechnique f\'{e}d\'{e}rale de Lausanne (EPFL), Leibniz-Institut f\"{u}r Astrophysik Potsdam (AIP), Max-Planck-Institut f\"{u}r Astronomie (MPIA Heidelberg), Max-Planck-Institut f\"{u}r Extraterrestrische Physik (MPE), Nanjing University, National Astronomical Observatories of China (NAOC), New Mexico State University, The Ohio State University, Pennsylvania State University, Smithsonian Astrophysical Observatory, Space Telescope Science Institute (STScI), the Stellar Astrophysics Participation Group, Universidad Nacional Aut\'{o}noma de M\'{e}xico, University of Arizona, University of Colorado Boulder, University of Illinois at Urbana-Champaign, University of Toronto, University of Utah, University of Virginia, Yale University, and Yunnan University.
\end{acknowledgements}

\section*{Data Availability}\label{sec:data_availability}
Data underpinning this article are available within the article itself and as online supplementary material. The following plots are also available at \url{https://doi.org/10.5281/zenodo.20763413} for each examined family: Distributions of proper orbital elements, $H$, $p_V$, and colour; KNN imputation outcomes (Fig.~\ref{fig:KNN_imputation}); core and halo albedo distributions (Fig.~\ref{fig:erigone_pv_density}); and $d$-vs-$H$ scatter plots (Fig.~\ref{fig:HvsD}). Our computer codes are available at \url{https://doi.org/10.5281/zenodo.20763146}.

\bibliographystyle{aa}
\bibliography{bibfile} %

\begin{appendix}
\section{Theory}

\subsection{ANN training}\label{sec:ANN training}
Training consists of iteratively adjusting the network weights and biases, collectively forming the vector of learnable parameters $\theta$, to minimise a Loss function $\mathcal{L}(\theta)$, which quantifies the discrepancy between predictions and targets across the training dataset.
Weights are multiplicative coefficients to the output of a neuron that, following addition of a constant bias, are applied as input to an activation function. The process of passing a value through an ANN layer can be formally represented as:
\begin{equation}
    \Vec{a}^{(1)} = \sigma \left(\boldsymbol{W}\Vec{a}^{(0)}+\Vec{b}\right)
\end{equation}
where $\Vec{a}^{(1)}$ is the vector representing the next layer, $\sigma$ is the vector of activation functions for each of the output neurons, $\Vec{a}^{(0)}$ is the previous layer, $\boldsymbol{W}$ is the matrix of all the weights connecting each layer, and $\Vec{b}$ is the bias vector.

Parameters are updated through gradient-based optimisation according to
\begin{equation}
\theta^{(t+1)} = \theta^{(t)} - \eta\, \nabla_{\theta}\mathcal{L},
\end{equation}
where $t$ indexes the optimisation step, $\eta$ is the learning rate, and $\nabla_{\theta}\mathcal{L}$ is the Loss function gradient with respect to the network weights and biases. Gradients are computed using back-propagation, applying the chain rule to propagate Loss derivatives from the output layer to earlier layers. Defining the pre-activation vector $\Vec{z}^{(l)}$ at layer $l$ as
\begin{equation}
\Vec{z}^{(l)} = \boldsymbol{W}^{(l)}\Vec{a}^{(l-1)}+\Vec{b}^{(l)},
\end{equation}
the gradients take the form
\begin{equation}
\frac{\partial \mathcal{L}}{\partial \boldsymbol{W}^{(l)}} = \Vec{\delta}^{(l)}\left(\Vec{a}^{(l-1)}\right)^{\mathsf{T}},
\qquad
\frac{\partial \mathcal{L}}{\partial \Vec{b}^{(l)}} = \Vec{\delta}^{(l)},
\end{equation}
where $\Vec{\delta}^{(l)} \equiv \partial \mathcal{L}/\partial \Vec{z}^{(l)}$ is the error signal at layer $l$, obtained recursively from the output layer backwards, and $\mathsf{T}$ is the transpose. The error signal quantifies the Loss response sensitivity to changes in the pre-activation of each neuron, therefore determining both the direction and magnitude of the parameter updates at that layer. For the output layer $L$, the error signal is given by
\begin{equation}
\Vec{\delta}^{(L)} = \frac{\partial \mathcal{L}}{\partial \Vec{a}^{(L)}} \odot \sigma'\!\left(\Vec{z}^{(L)}\right),
\end{equation}
while for hidden layers it propagates according to
\begin{equation}
\Vec{\delta}^{(l)} = \left(\boldsymbol{W}^{(l+1)}\right)^{\mathsf{T}} \Vec{\delta}^{(l+1)} \odot \sigma'\!\left(\Vec{z}^{(l)}\right),
\end{equation}
with $\sigma'$ the derivative of the activation function and the $\odot$ operator denoting element-wise multiplication. Repeating the process over many epochs reduces $\mathcal{L}$ and yields an optimised set of parameters. Once trained, the ANN can be applied to previously unseen data. In a multi-class classification setting, output layer activations provide a score or probability per class. The predicted class corresponds to the output neuron with the largest value.

\subsection{KNN imputation \label{sec:knn_theory}}
\begin{figure*}
    \centering \includegraphics[width=0.90\textwidth]{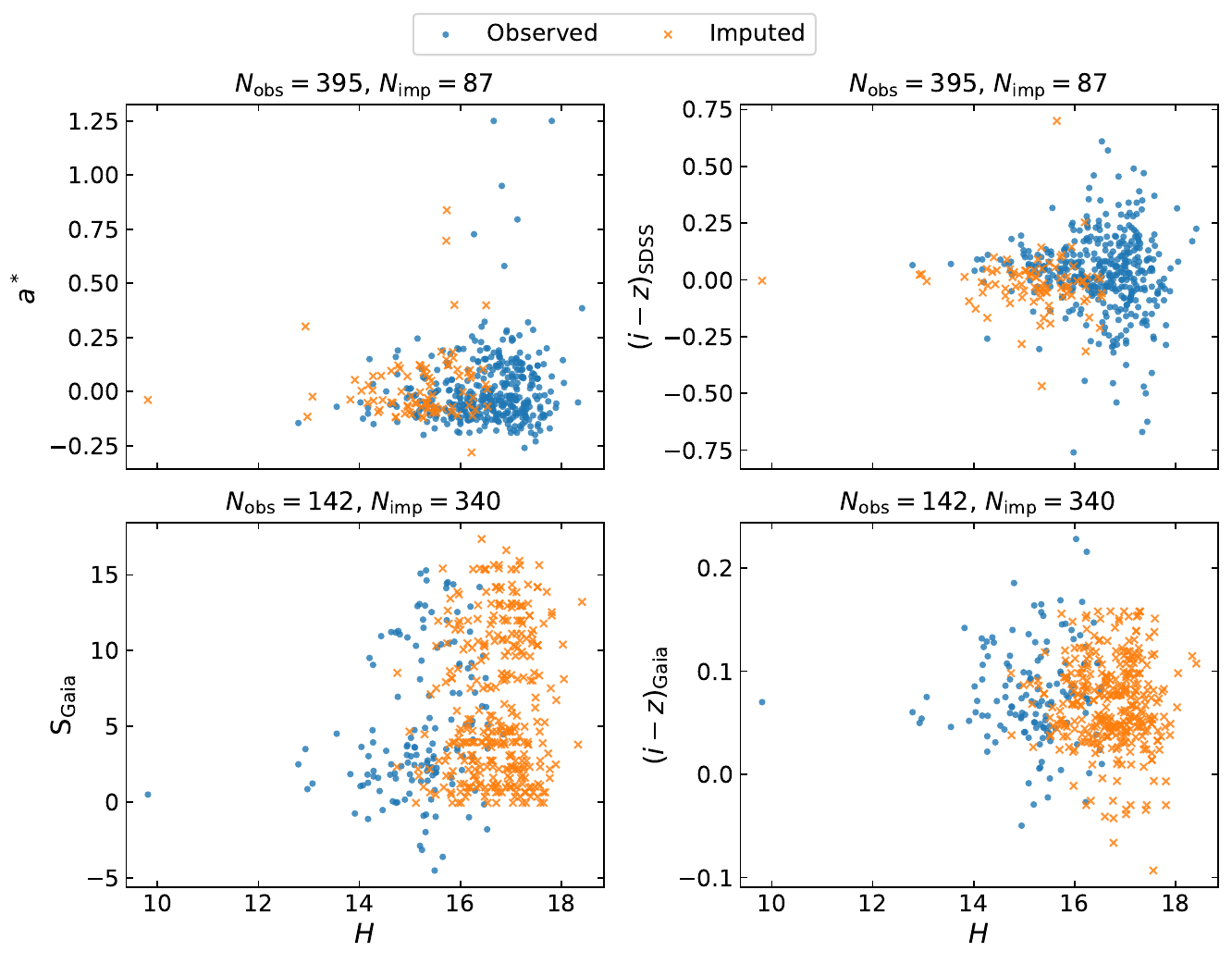}
    \caption{
    Catalogue (blue) and imputed (amber) colours for Erigone family asteroids. Each imputation corresponds to the $y$-axis value, so when $y \equiv a^{\ast}$ the plot shows the asteroids with imputed $a^{\ast}$ values as amber.}   \label{fig:KNN_imputation}
\end{figure*}

Given $N$ objects with paired measurements $(x_i, y_i)$, KNN regression estimates a missing value $\hat{y}(x_0)$ for an object with known $x_0$ by identifying the set $\mathcal{N}_k(x_0)$ of $k$ nearest neighbours in $x$-space,
\begin{equation}
\mathcal{N}_k(x_0) = \operatorname{argmin}_{k} |x_i - x_0| ,
\end{equation}
and computing the mean of the corresponding target values as
\begin{equation}
\hat{y}(x_0) = \frac{1}{k}\!\!\sum_{\;i \in \mathcal{N}_k(x_0)}\!\!\!\!y_i\mbox{.}
\end{equation}
When $y$ is missing but $x$ is available, $\hat{y}$ is estimated using neighbours selected in $x$-space; conversely, missing $x$ values are estimated using neighbours selected in $y$-space. The choice of $k$ is important as a low number may skew the predicted value if neighbour data are too noisy, while too large a $k$ would smooth out any local features. We found that a fixed value of $k=5$ provided a reasonable balance between sensitivity and local structure against noise suppression. An example is shown in Fig.~\ref{fig:KNN_imputation} for asteroids belonging to the Erigone family.

\subsection{Adjusted Rand Index}\label{sec: ari}
The Adjusted Rand Index (ARI) quantifies  agreement between network predictions, while
 accounting for agreement expected from random assignment of members. For two different clusterings of the same $N$ objects, we construct a contingency table where each entry $n_{ij}$ is the number of objects assigned to cluster $i$ in the first clustering and cluster $j$ in the second clustering. Let
\begin{equation}
a_i = \sum_j n_{ij}, \qquad
b_j = \sum_i n_{ij},
\end{equation}

where $a_i$ is the total number of objects in cluster $i$ of the first clustering, and $b_j$ is the total number of objects in cluster $j$ of the second clustering.
The Adjusted Rand Index is defined as
\begin{equation}
\mathrm{ARI}
=
\frac{
\displaystyle
\sum_{ij} \binom{n_{ij}}{2}
-
\frac{
\displaystyle
\sum_i \binom{a_i}{2}
\sum_j \binom{b_j}{2}
}{
\displaystyle
\binom{N}{2}
}
}{
\displaystyle
\frac{1}{2}
\left[
\sum_i \binom{a_i}{2}
+
\sum_j \binom{b_j}{2}
\right]
-
\frac{
\displaystyle
\sum_i \binom{a_i}{2}
\sum_j \binom{b_j}{2}
}{
\displaystyle
\binom{N}{2}
}
}.
\end{equation}

where $\binom{N}{2}$ is the total number of pairs from $N$ objects common to the two clusterings and $\sum_{ij} \binom{n_{ij}}{2}$ represents the number of object pairs placed in the same cluster in both clusterings. The second term in the numerator and denominator 
is the expected number of agreeing pairs under random assignment. The denominator normalises the statistic by subtracting this same expected term from the maximum possible agreement. An ARI value of unity corresponds to identical clusterings, while a value of zero corresponds to agreement consistent with random assignment. The case $\mathrm{ARI}$$<$0 corresponds to worse-than-random assignment.

\subsection{Directional Containment}\label{directional_containment}
We compute the directional containment between predictions to quantify overlap of halo sets identified by different networks. If $H_i$ and $H_j$ denote the halo populations identified by networks $i$ and $j$ respectively, the directional containment of $i$ within $j$ is defined as
\begin{equation}
C_{i \rightarrow j}
=
\frac{
\left| H_i \cap H_j \right|
}{
\left| H_i \right|
},
\end{equation}
where $|H_i|$ is the number of objects in $H_i$, and $|H_i \cap H_j|$ is the number of objects common to both sets.

The quantity $C_{i \rightarrow j}$ takes values between zero and unity and measures the fraction of objects identified by network $i$ that are also identified by network $j$.
The limiting cases are:
\begin{itemize}[leftmargin=*]
    \item $C_{i \rightarrow j} = 1$, corresponding to $H_i \subseteq H_j$;
    \item $C_{i \rightarrow j} = 0$, corresponding to $H_i \cap H_j = \varnothing$.
\end{itemize}

In general, containment is not symmetric, i.e.
\begin{equation}
C_{i \rightarrow j} \neq C_{j \rightarrow i}
\end{equation}
and the full matrix of $C_{i \rightarrow j}$ shows directional subset relations between halo populations.

\onecolumn
\section{Tables}

\begin{table*}
\centering
\caption{Summary of classification workflow, with each stage receiving the previous stage output as its input.}
\label{tab:workflow_stages}
\flushleft\vspace{-0.3cm}
\begin{tabular}{p{0.14\textwidth}@{}p{0.22\textwidth} p{0.20\textwidth} p{0.22\textwidth} l}
\hline
Stage & Input & Output & Selection criterion & Location \\
\hline \noalign{\smallskip}
Feature testing & $127$ feature combinations; $\sim$17,000 IMB asteroids with all features; $100$ Optuna trials each, up to $200$ epochs & Group-averaged Recall and Loss per combination & Identify which feature types raise Recall & Sec.~\ref{sec: feature tests} \\
\noalign{\smallskip}
Expert ensemble & Baseline plus one physical dataset at a time; all IMB asteroids with the required features ($17{,}049$--$319{,}199$) & Eight\,tuned\,expert\,networks (Appendix\,Table~\ref{tab:feature_test_hyperparams_new}) & Maximise the number of asteroids seen by each network & Sec.~\ref{sec:mixture_of_experts} \\
\noalign{\smallskip}
Epoch testing & Expert feature sets plus $+H, a^{\ast}, S_{\mathrm{Gaia}}$; $20$ runs per set, $50$--$500$ epochs & Recall versus training length per family and run & Predictions after $500$ epochs adopted & Sec.~\ref{sec:epoch_testing} \\
\noalign{\smallskip}
Plurality voting & $20$ runs per feature set & One label per asteroid per feature set & Class with the most votes & Sec.~\ref{sec:epoch_testing} \\
\noalign{\smallskip}\hline
\end{tabular}
\end{table*}

\footnotesize
\setlength{\tabcolsep}{2pt}
\begin{longtable}{l@{  }p{0.15\textwidth}@{ }c@{  }c c c c c c c@{}c@{  }c@{}}
\caption{Halo diagnostic information.}
\label{tab:halo_diagnostics}\\ \hline \noalign{\smallskip}
Family & Feature set & Recall & $N_{\mathrm{core}}$ & $N_{\mathrm{halo}}$ & $r$ & $\langle H\rangle_{\mathrm{core}}$ & $\langle H\rangle_{\mathrm{halo}}$ & $\langle d\rangle_{\mathrm{core}}$ & $\langle d\rangle_{\mathrm{halo}}$ & $\Delta\tilde{p}_{V,\mathrm{h-c}}$ & $\Delta\tilde{p}_{V,\mathrm{h-b}}$ \\ \noalign{\smallskip}\hline
\endfirsthead

\hline \noalign{\smallskip}
Family & Feature set & Recall & $N_{\mathrm{core}}$ & $N_{\mathrm{halo}}$ & $r$ & $\langle H\rangle_{\mathrm{core}}$ & $\langle H\rangle_{\mathrm{halo}}$ & $\langle d\rangle_{\mathrm{core}}$ & $\langle d\rangle_{\mathrm{halo}}$ & $\Delta\tilde{p}_{V,\mathrm{h-c}}$ & $\Delta\tilde{p}_{V,\mathrm{h-b}}$ \\ \noalign{\smallskip}
\hline \noalign{\smallskip}
\endhead

\hline
\endfoot

\hline
\noalign{\smallskip}
\multicolumn{12}{p{0.9\textwidth}}{{\bf Notes.} Beginning from Column 3 from left to right: Network Recall; Number of core family members, of predicted halo candidates and their ratio; mean $H$ and $d$; median albedo offsets between halo and core, and between halo and background.}
\endlastfoot
\noalign{\smallskip}
302 Clarissa & $(a_p, e_p, \sin i_p)$ & 0.369 & 179 & 26 &  0.15 & $17.19$$\pm$$0.73$ & $18.42$$\pm$$0.76$ & $0.009$$\pm$$0.004$ & $0.004$$\pm$$0.002$ & - & - \\
           & +$a^{\ast}$, $(i-z)_{\mathrm{SDSS}}$ & 0.000 & 35 & 2 & 0.06 & $16.90$$\pm$$1.21$ & $15.03$$\pm$$1.04$ & $0.008$$\pm$$0.004$ & $0.009$$\pm$$0.001$ & 0.322 & 0.291 \\
           & +$p_V$, $a^{\ast}$, $(i-z)_{\mathrm{SDSS}}$, S$_{\mathrm{Gaia}}$, $(i-z)_{\mathrm{Gaia}}$ & 0.733 & 15 & 0 & 0 &   $16.47$$\pm$$1.49$ & - & $0.006$$\pm$$0.003$ & - & - & - \\
           & +$a^{\ast}$, $(i-z)_{\mathrm{SDSS}}$, S$_{\mathrm{Gaia}}$, $(i-z)_{\mathrm{Gaia}}$ & 0.971 & 35 & 1 &  0.03 & $16.90$$\pm$$1.21$ & $16.77$$\pm$$0.00$ & $0.008$$\pm$$0.004$ & $0.002$$\pm$$0.000$ & - & - \\
           & +$H$ & 0.832 & 179 & 21 & 0.12 & $17.19$$\pm$$0.73$ & $17.59$$\pm$$0.28$ & $0.009$$\pm$$0.004$ & $0.008$$\pm$$0.003$ & 0.031 & 0.013 \\
           & +$H$, $a^{\ast}$, S$_{\mathrm{Gaia}}$ & 1.000 & 35 & 2 & 0.06 & $16.90$$\pm$$1.21$ & $16.88$$\pm$$0.11$ & $0.008$$\pm$$0.004$ & $0.004$$\pm$$0.002$ & - & - \\
           & +$H$, $p_V$ & 0.985 & 68 & 3 & 0.04 & $16.86$$\pm$$0.89$ & $16.97$$\pm$$1.07$ & $0.008$$\pm$$0.004$ & $0.012$$\pm$$0.001$ & 0.011 & $-0.007$ \\
           & +$p_V$ & 1.000 & 68 & 23 &  0.33 & $16.86$$\pm$$0.89$ & $16.13$$\pm$$1.74$ & $0.008$$\pm$$0.004$ & $0.017$$\pm$$0.008$ & 0.000 & -0.019 \\
           & +S$_{\mathrm{Gaia}}$, $(i-z)_{\mathrm{Gaia}}$ & 1.000 & 35 & 3 &  0.09 &$16.90$$\pm$$1.21$ & $16.40$$\pm$$0.67$ & $0.008$$\pm$$0.004$ & $0.007$$\pm$$0.004$ & 0.013 & -0.024 \\
\noalign{\smallskip}
\hline
\noalign{\smallskip}
163 Erigone & $(a_p, e_p, \sin i_p)$ & 0.000 & 1776 & 0 &  0 & $16.82$$\pm$$0.83$ & - & $0.024$$\pm$$0.011$ & - & - & - \\
           & +$a^{\ast}$, $(i-z)_{\mathrm{SDSS}}$ & 0.938 & 482 & 151 &  0.31 & $16.28$$\pm$$1.00$ & $16.73$$\pm$$1.13$ & $0.021$$\pm$$0.010$ & $0.024$$\pm$$0.010$ & 0.002 & -0.194 \\
           & +$p_V$, $a^{\ast}$, $(i-z)_{\mathrm{SDSS}}$, S$_{\mathrm{Gaia}}$, $(i-z)_{\mathrm{Gaia}}$ & 0.971 & 314 & 34 &  0.11  & $16.05$$\pm$$1.01$ & $16.26$$\pm$$0.85$ & $0.020$$\pm$$0.010$ & $0.023$$\pm$$0.012$ & -0.003 & -0.199 \\
           & +$a^{\ast}$, $(i-z)_{\mathrm{SDSS}}$, S$_{\mathrm{Gaia}}$, $(i-z)_{\mathrm{Gaia}}$ & 0.948 & 482 & 29 & 0.06 & $16.28$$\pm$$1.00$ & $17.35$$\pm$$0.87$ & $0.021$$\pm$$0.010$ & $0.020$$\pm$$0.009$ & 0.003 & -0.170 \\
           & +$H$ & 0.832 & 1776 & 238 & 0.13   &$16.82$$\pm$$0.83$ & $17.14$$\pm$$0.65$ & $0.024$$\pm$$0.011$ & $0.024$$\pm$$0.011$ & 0.001 & -0.139 \\
           & +$H$, $a^{\ast}$, S$_{\mathrm{Gaia}}$ & 0.948 & 482 & 43 & 0.09 & $16.28$$\pm$$1.00$ & $16.58$$\pm$$0.91$ & $0.021$$\pm$$0.010$ & $0.021$$\pm$$0.011$ & 0.005 & -0.169 \\
           & +$H$, $p_V$ & 0.939 & 936 & 113 & 0.12 & $16.54$$\pm$$0.87$ & $16.92$$\pm$$0.77$ & $0.022$$\pm$$0.010$ & $0.025$$\pm$$0.012$ & -0.001 & -0.146 \\
           & +$p_V$ & 0.990 & 936 & 414 & 0.44 & $16.54$$\pm$$0.87$ & $17.30$$\pm$$0.94$ & $0.022$$\pm$$0.010$ & $0.031$$\pm$$0.014$ & 0.000 & -0.147 \\
           & +S$_{\mathrm{Gaia}}$, $(i-z)_{\mathrm{Gaia}}$ & 0.956 & 482 & 74 & 0.15 & $16.28$$\pm$$1.00$ & $16.93$$\pm$$1.09$ & $0.021$$\pm$$0.010$ & $0.023$$\pm$$0.011$ & 0.004 & -0.172 \\ \noalign{\smallskip}
\hline
\noalign{\smallskip}
313 Chaldaea & $(a_p, e_p, \sin i_p)$ & 0.000 & 132 & 0 & 0   & $16.00$$\pm$$1.13$ & - & $0.035$$\pm$$0.021$ & - & - & - \\
           & +$a^{\ast}$, $(i-z)_{\mathrm{SDSS}}$ & 0.000 & 66 & 0 & 0 &  $15.38$$\pm$$1.20$ & - & $0.032$$\pm$$0.018$ & - & - & - \\
           & +$p_V$, $a^{\ast}$, $(i-z)_{\mathrm{SDSS}}$, S$_{\mathrm{Gaia}}$, $(i-z)_{\mathrm{Gaia}}$ & 0.621 & 66 & 5 &  0.08  & $15.38$$\pm$$1.20$ & $15.11$$\pm$$1.55$ & $0.032$$\pm$$0.018$ & $0.030$$\pm$$0.015$ & -0.010 & -0.043 \\
           & +$a^{\ast}$, $(i-z)_{\mathrm{SDSS}}$, S$_{\mathrm{Gaia}}$, $(i-z)_{\mathrm{Gaia}}$ & 0.500 & 66 & 7 & 0.11 & $15.38$$\pm$$1.20$ & $16.86$$\pm$$1.28$ & $0.032$$\pm$$0.018$ & $0.018$$\pm$$0.014$ & -0.017 & -0.049 \\
           & +$H$ & 0.205 & 132 & 11 &  0.08  &$16.00$$\pm$$1.13$ & $15.54$$\pm$$0.68$ & $0.035$$\pm$$0.021$ & $0.026$$\pm$$0.017$ & 0.000 & -0.022 \\
           & +$H$, $a^{\ast}$, S$_{\mathrm{Gaia}}$ & 0.606 & 66 & 10 &  0.15  & $15.38$$\pm$$1.20$ & $15.49$$\pm$$1.25$ & $0.032$$\pm$$0.018$ & $0.024$$\pm$$0.013$ & -0.011 & -0.044 \\
           & +$H$, $p_V$ & 0.523 & 132 & 20 &  0.15 & $16.00$$\pm$$1.13$ & $16.07$$\pm$$1.15$ & $0.035$$\pm$$0.021$ & $0.026$$\pm$$0.014$ & -0.008 & -0.031 \\
           & +$p_V$ & 0.000 & 132 & 0 &  0  & $16.00$$\pm$$1.13$ & - & $0.035$$\pm$$0.021$ & - & - & - \\
           & +S$_{\mathrm{Gaia}}$, $(i-z)_{\mathrm{Gaia}}$ & 0.500 & 66 & 12 &  0.18 & $15.38$$\pm$$1.20$ & $16.55$$\pm$$1.42$ & $0.032$$\pm$$0.018$ & $0.018$$\pm$$0.011$ & -0.011 & -0.044 \\
\noalign{\smallskip}
\hline
\noalign{\smallskip}
84 Klio & $(a_p, e_p, \sin i_p)$ & 0.000 & 325 & 0 & 0 & $16.06$$\pm$$1.07$ & - & $0.044$$\pm$$0.024$ & - & - & - \\
           & +$a^{\ast}$, $(i-z)_{\mathrm{SDSS}}$ & 0.000 & 154 & 0 & 0  & $15.56$$\pm$$1.25$ & - & $0.042$$\pm$$0.022$ & - & - & - \\
 & +$p_V$, $a^{\ast}$, $(i-z)_{\mathrm{SDSS}}$, S$_{\mathrm{Gaia}}$, $(i-z)_{\mathrm{Gaia}}$ & 0.727 & 154 & 37 &  0.24  &$15.56$$\pm$$1.25$ & $15.49$$\pm$$1.23$ & $0.042$$\pm$$0.022$ & $0.032$$\pm$$0.021$ & -0.006 & -0.137 \\
           & +$a^{\ast}$, $(i-z)_{\mathrm{SDSS}}$, S$_{\mathrm{Gaia}}$, $(i-z)_{\mathrm{Gaia}}$ & 0.682 & 154 & 26 &  0.17  & $15.56$$\pm$$1.25$ & $15.92$$\pm$$0.80$ & $0.042$$\pm$$0.022$ & $0.039$$\pm$$0.021$ & 0.008 & -0.120 \\
    & +$H$ & 0.157 & 325 & 29 &  0.09  & $16.06$$\pm$$1.07$ & $15.55$$\pm$$0.81$ & $0.044$$\pm$$0.024$ & $0.033$$\pm$$0.020$ & 0.029 & -0.022 \\
           & +$H$, $a^{\ast}$, S$_{\mathrm{Gaia}}$ & 0.565 & 154 & 37 &  0.24  &  $15.56$$\pm$$1.25$ & $15.61$$\pm$$0.92$ & $0.042$$\pm$$0.022$ & $0.029$$\pm$$0.018$ & 0.004 & -0.126 \\
     84 Klio (contd)    & +$H$, $p_V$ & 0.748 & 325 & 83 & 0.26  &$16.06$$\pm$$1.07$ & $16.17$$\pm$$0.91$ & $0.044$$\pm$$0.024$ & $0.033$$\pm$$0.020$ & -0.001 & -0.055 \\
           & +$p_V$ & 0.858 & 325 & 171 & 0.53  & $16.06$$\pm$$1.07$ & $16.47$$\pm$$1.22$ & $0.044$$\pm$$0.024$ & $0.046$$\pm$$0.029$ & -0.002 & -0.098 \\
           & +S$_{\mathrm{Gaia}}$, $(i-z)_{\mathrm{Gaia}}$ & 0.649 & 154 & 50 &0.32 &$15.56$$\pm$$1.25$ & $15.83$$\pm$$1.02$ & $0.042$$\pm$$0.022$ & $0.031$$\pm$$0.019$ & 0.003 & -0.127 \\
\noalign{\smallskip}
\hline
\noalign{\smallskip}
752 Sulamitis & $(a_p, e_p, \sin i_p)$ & 0.535 & 303 & 89 &  0.29  & $16.52$$\pm$$0.93$ & $18.20$$\pm$$0.64$ & $0.028$$\pm$$0.015$ & $0.024$$\pm$$0.013$ & -0.004 & -0.189 \\
           & +$a^{\ast}$, $(i-z)_{\mathrm{SDSS}}$ & 0.726 & 84 & 17 &  0.20  &  $15.82$$\pm$$1.18$ & $15.04$$\pm$$1.33$ & $0.022$$\pm$$0.013$ & $0.020$$\pm$$0.008$ & 0.095 & -0.128 \\
           & +$p_V$, $a^{\ast}$, $(i-z)_{\mathrm{SDSS}}$, S$_{\mathrm{Gaia}}$, $(i-z)_{\mathrm{Gaia}}$ & 0.968 & 63 & 7 &  0.11  & $15.50$$\pm$$1.12$ & $15.07$$\pm$$1.05$ & $0.020$$\pm$$0.011$ & $0.023$$\pm$$0.006$ & 0.012 & -0.211 \\
           & +$a^{\ast}$, $(i-z)_{\mathrm{SDSS}}$, S$_{\mathrm{Gaia}}$, $(i-z)_{\mathrm{Gaia}}$ & 0.964 & 84 & 5 &  0.06  & $15.82$$\pm$$1.18$ & $15.71$$\pm$$0.66$ & $0.022$$\pm$$0.013$ & $0.027$$\pm$$0.009$ & 0.015 & -0.207 \\
           & +$H$ & 0.838 & 303 & 49 & 0.16  & $16.52$$\pm$$0.93$ & $16.71$$\pm$$0.98$ & $0.028$$\pm$$0.015$ & $0.029$$\pm$$0.017$ & 0.012 & -0.175 \\
           & +$H$, $a^{\ast}$, S$_{\mathrm{Gaia}}$ & 0.940 & 84 & 12 &  0.14 & $15.82$$\pm$$1.18$ & $15.45$$\pm$$0.75$ & $0.022$$\pm$$0.013$ & $0.022$$\pm$$0.012$ & 0.021 & -0.202 \\
           & +$H$, $p_V$ & 0.927 & 177 & 18 &  0.10  & $16.20$$\pm$$0.98$ & $16.34$$\pm$$0.96$ & $0.026$$\pm$$0.014$ & $0.023$$\pm$$0.014$ & -0.001 & -0.188 \\
           & +$p_V$ & 0.983 & 177 & 59 & 0.33  & $16.20$$\pm$$0.98$ & $16.52$$\pm$$1.49$ & $0.026$$\pm$$0.014$ & $0.035$$\pm$$0.019$ & -0.001 & -0.186 \\
           & +S$_{\mathrm{Gaia}}$, $(i-z)_{\mathrm{Gaia}}$ & 0.905 & 84 & 9 & 0.11 & $15.82$$\pm$$1.18$ & $15.35$$\pm$$0.75$ & $0.022$$\pm$$0.013$ & $0.021$$\pm$$0.011$ & 0.072 & -0.151 \\
\noalign{\smallskip}
\hline \noalign{\smallskip}
623 Chimaera & $(a_p, e_p, \sin i_p)$ & 0.000 & 108 & 0 & 0  & $16.11$$\pm$$0.97$ & - & $0.031$$\pm$$0.014$ & - & - & - \\
           & +$a^{\ast}$, $(i-z)_{\mathrm{SDSS}}$ & 0.000 & 42 & 0 & 0 & $15.55$$\pm$$1.21$ & - & $0.026$$\pm$$0.014$ & - & - & - \\
           & +$p_V$, $a^{\ast}$, $(i-z)_{\mathrm{SDSS}}$, S$_{\mathrm{Gaia}}$, $(i-z)_{\mathrm{Gaia}}$ & 0.923 & 39 & 5 &  0.13 & $15.47$$\pm$$1.22$ & $16.08$$\pm$$0.41$ & $0.027$$\pm$$0.014$ & $0.028$$\pm$$0.018$ & 0.004 & -0.083 \\
           & +$a^{\ast}$, $(i-z)_{\mathrm{SDSS}}$, S$_{\mathrm{Gaia}}$, $(i-z)_{\mathrm{Gaia}}$ & 0.976 & 42 & 3 & 0.07 & $15.55$$\pm$$1.21$ & $17.36$$\pm$$1.17$ & $0.026$$\pm$$0.014$ & $0.028$$\pm$$0.020$ & 0.022 & -0.062 \\
           & +$H$ & 0.796 & 108 & 14 & 0.13  & $16.11$$\pm$$0.97$ & $16.34$$\pm$$0.82$ & $0.031$$\pm$$0.014$ & $0.024$$\pm$$0.015$ & 0.009 & -0.050 \\
           & +$H$, $a^{\ast}$, S$_{\mathrm{Gaia}}$ & 0.976 & 42 & 8 & 0.19 & $15.55$$\pm$$1.21$ & $15.76$$\pm$$0.97$ & $0.026$$\pm$$0.014$ & $0.026$$\pm$$0.016$ & 0.014 & -0.072 \\
           & +$H$, $p_V$ & 0.854 & 82 & 15 & 0.18 & $16.02$$\pm$$1.07$ & $16.60$$\pm$$0.47$ & $0.030$$\pm$$0.015$ & $0.033$$\pm$$0.018$ & 0.005 & -0.056 \\
           & +$p_V$ & 0.878 & 82 & 33 & 0.40  & $16.02$$\pm$$1.07$ & $17.00$$\pm$$0.72$ & $0.030$$\pm$$0.015$ & $0.030$$\pm$$0.017$ & -0.003 & -0.067 \\
           & +S$_{\mathrm{Gaia}}$, $(i-z)_{\mathrm{Gaia}}$ & 1.000 & 42 & 9 & 0.21  & $15.55$$\pm$$1.21$ & $16.11$$\pm$$1.31$ & $0.026$$\pm$$0.014$ & $0.026$$\pm$$0.017$ & 0.014 & -0.072 \\
\noalign{\smallskip}
\hline
\noalign{\smallskip}
329 Svea & $(a_p, e_p, \sin i_p)$ & 0.000 & 48 & 0 & 0  &  $16.26$$\pm$$1.25$ & - & $0.029$$\pm$$0.014$ & - & - & - \\
           & +$a^{\ast}$, $(i-z)_{\mathrm{SDSS}}$ & 0.000 & 13 & 0 & 0 & $15.21$$\pm$$1.91$ & - & $0.024$$\pm$$0.013$ & - & - & - \\
           & +$p_V$, $a^{\ast}$, $(i-z)_{\mathrm{SDSS}}$, S$_{\mathrm{Gaia}}$, $(i-z)_{\mathrm{Gaia}}$ & 0.846 & 13 & 0 & 0 & $15.21$$\pm$$1.91$ & - & $0.024$$\pm$$0.013$ & - & - & - \\
           & +$a^{\ast}$, $(i-z)_{\mathrm{SDSS}}$, S$_{\mathrm{Gaia}}$, $(i-z)_{\mathrm{Gaia}}$ & 1.000 & 13 & 2 & 0.15  & $15.21$$\pm$$1.91$ & $16.23$$\pm$$0.59$ & $0.024$$\pm$$0.013$ & $0.032$$\pm$$0.003$ & - & - \\
           & +$H$ & 0.604 & 48 & 7 & 0.15 & $16.26$$\pm$$1.25$ & $16.73$$\pm$$0.11$ & $0.029$$\pm$$0.014$ & $0.027$$\pm$$0.012$ & -0.011 & -0.107 \\
           & +$H$, $a^{\ast}$, S$_{\mathrm{Gaia}}$ & 0.769 & 13 & 0 & 0 & $15.21$$\pm$$1.91$ & - & $0.024$$\pm$$0.013$ & - & - & - \\
           & +$H$, $p_V$ & 0.889 & 36 & 8 & 0.22 & $16.08$$\pm$$1.38$ & $16.80$$\pm$$0.37$ & $0.027$$\pm$$0.013$ & $0.033$$\pm$$0.007$ & $-0.007$ & -0.137 \\
           & +$p_V$ & 0.000 & 36 & 0 & 0 & $16.08$$\pm$$1.38$ & - & $0.027$$\pm$$0.013$ & - & - & - \\
           & +S$_{\mathrm{Gaia}}$, $(i-z)_{\mathrm{Gaia}}$ & 0.769 & 13 & 2 & 0.15 & $15.21$$\pm$$1.91$ & $16.23$$\pm$$0.59$ & $0.024$$\pm$$0.013$ & $0.032$$\pm$$0.003$ & - & - \\
\end{longtable}
\normalsize
\begin{table*}[!h]
\centering
\caption{Best-performing ANN and hyperparameter set for each expert network feature combination.}
\label{tab:feature_test_hyperparams_new}
\setlength{\tabcolsep}{3pt}
\renewcommand{\arraystretch}{0.90}
\vspace{-0.1cm}
\begin{tabular}{l@{}c@{ }c@{ }c@{}ccc@{ }c@{ }c@{}}
\hline
\vspace{3pt}
Parameter
& $a_p, e_p, \sin i_p$
& + $H$
& + $p_V$
& + $H, p_V$
& + $a^{\ast}, (i\!-\!z)_{\mathrm{SDSS}}$
& \begin{minipage}{1.3cm}
+ $S_{\mathrm{Gaia}}, \\ (i\!-\!z)_{\mathrm{Gaia}}$
\end{minipage}
&
 \begin{minipage}{2cm}
+ $a^{\ast}, \\ (i\!-\!z)_{\mathrm{SDSS}}, \\ S_{\mathrm{Gaia}},(i\!-\!z)_{\mathrm{Gaia}}$
\end{minipage}
&
 \begin{minipage}{2cm}
+ $p_{V}, a^{\ast}, \\ (i\!-\!z)_{\mathrm{SDSS}}, \\ S_{\mathrm{Gaia}}, (i\!-\!z)_{\mathrm{Gaia}}$
\end{minipage}\\

\hline \noalign{\smallskip}
\# of asteroids
& 319,199
& 319,199
& 29,065
& 29,065
& 47,013
& 47,013
& 47,013
& 17,049 \\%
\hline \noalign{\smallskip}
Hidden layers
& 62:47:64
& 57:55
& 64:44:23:52
& 52:21
& 38:30:46
& 64:30
& 32:49
& 45:53 \vspace{6pt}\\

Dropouts
& 0.02:0.04:0.04
& 0.07:0.04
& 0.01:0.20:0.28:0.27
& 0.00:0.04
& 0.04:0.18:0.13
& 0.23:0.05
& 0.00:0.10
& 0.06:0.34 \vspace{6pt}\\

Activation
& LReLU
& LReLU
& GELU
& GELU
& GELU
& GELU
& LReLU
& GELU \vspace{6pt}\\

Learning rate
& $2.27{\times}10^{-3}$
& $4.76{\times}10^{-3}$
& $5.01{\times}10^{-3}$
& $5.60{\times}10^{-3}$
& $1.75{\times}10^{-3}$
& $1.41{\times}10^{-3}$
& $1.42{\times}10^{-3}$
& $5.72{\times}10^{-3}$ \vspace{6pt}\\

Batch size
& 256
& 64
& 64
& 128
& 64
& 64
& 128
& 64 \vspace{6pt}\\

Optimiser
& AdamW
& AdamW
& AdamW
& AdamW
& AdamW
& AdamW
& AdamW
& AdamW \vspace{6pt} \\

Weight decay
& $1.05{\times}10^{-6}$
& $2.55{\times}10^{-8}$
& $8.63{\times}10^{-6}$
& $3.74{\times}10^{-5}$
& $3.03{\times}10^{-6}$
& $2.84{\times}10^{-8}$
& $1.98{\times}10^{-8}$
& $1.01{\times}10^{-8}$  \vspace{6pt}\\

Validation split
& 0.223
& 0.143
& 0.212
& 0.111
& 0.178
& 0.144
& 0.159
& 0.197
\vspace{6pt}\\
Early stopping \\patience
& 20
& 11
& 18
& 18
& 13
& 20
& 15
& 12 \\
\hline
\end{tabular}
\vspace{-2mm}
\tablefoot{All models include the proper orbital elements $(a_p, e_p, \sin{i_p})$ in addition to the listed physical features.}
\end{table*}

\begin{table*}
\caption{Independent validation of family halo members with taxonomic catalogue information as described in Sec.~\ref{sec:taxonomy_validation}.}
\label{tab:halo_validation}
\centering\vspace{-0.1cm}
\begin{tabular}{l l l c c c}
\hline \noalign{\smallskip}
Family & Test & Network & Core & Halo & Background \\
\hline \noalign{\smallskip}
163 Erigone & DES & $+H$ & 81\% (89) & 80\% (10) & 26\% (1133) \\
 & & $+p_V$ & 100\% (45) & 93\% (14) & 56\% (158) \\
 & & $+H,p_V$ & 100\% (45) & 100\% (8) & 56\% (84) \\
 & Gaia DR3 & $+H$ & 82\% (78) & 67\% (3) & 31\% (749) \\
 & & $+p_V$ & 88\% (64) & 50\% (8) & 33\% (899) \\
 & & $+H,p_V$ & 88\% (64) & 100\% (2) & 31\% (422) \\
 & $p_V<0.12$ & $+a^*,(i-z)_{\rm SDSS}$ & 93\% (314) & 82\% (62) & 25\% (682) \\
 & & $+S_{\rm Gaia},(i-z)_{\rm Gaia}$ & 93\% (314) & 79\% (28) & 30\% (611) \\
 & & $+a^*,(i-z)_{\rm SDSS},S_{\rm Gaia},(i-z)_{\rm Gaia}$ & 93\% (314) & 100\% (7) & 31\% (632) \\
 & & $+H,a^*,S_{\rm Gaia}$ & 93\% (314) & 81\% (21) & 31\% (618) \\
\hline \noalign{\smallskip}
84 Klio & DES & $+p_V$ & 100\% (20) & 100\% (7) & 61\% (407) \\
 & & $+H,p_V$ & 100\% (20) & 100\% (3) & 66\% (302) \\
 & Gaia DR3 & $+H$ & 90\% (61) & 33\% (6) & 35\% (2381) \\
 & & $+p_V$ & 90\% (61) & 100\% (15) & 34\% (2411) \\
 & & $+H,p_V$ & 90\% (61) & 100\% (6) & 39\% (1634) \\
 & $p_V<0.12$ & $+S_{\rm Gaia},(i-z)_{\rm Gaia}$ & 95\% (154) & 85\% (34) & 38\% (3341) \\
 & & $+a^*,(i-z)_{\rm SDSS},S_{\rm Gaia},(i-z)_{\rm Gaia}$ & 95\% (154) & 89\% (18) & 38\% (3357) \\
 & & $+H,a^*,S_{\rm Gaia}$ & 95\% (154) & 88\% (25) & 38\% (3350) \\
\hline \noalign{\smallskip}
752 Sulamitis & Gaia DR3 & $+H$ & 87\% (23) & 0\% (2) & 21\% (676) \\
 & & $+p_V$ & 91\% (22) & 33\% (6) & 28\% (520) \\
 & & $+H,p_V$ & 91\% (22) & 0\% (1) & 26\% (457) \\
 & $p_V<0.12$ & $+a^*,(i-z)_{\rm SDSS}$ & 97\% (63) & 40\% (10) & 16\% (558) \\
 & & $+S_{\rm Gaia},(i-z)_{\rm Gaia}$ & 97\% (63) & 56\% (9) & 16\% (559) \\
 & & $+a^*,(i-z)_{\rm SDSS},S_{\rm Gaia},(i-z)_{\rm Gaia}$ & 97\% (63) & 75\% (4) & 16\% (564) \\
 & & $+H,a^*,S_{\rm Gaia}$ & 97\% (63) & 56\% (9) & 16\% (559) \\
\hline \noalign{\smallskip}
313 Chaldaea & DES & $+H$ & 100\% (7) & 100\% (1) & 58\% (563) \\
 & Gaia DR3 & $+H$ & 96\% (27) & 50\% (2) & 49\% (855) \\
 & & $+H,p_V$ & 96\% (27) & 100\% (3) & 55\% (671) \\
 & $p_V<0.12$ & $+S_{\rm Gaia},(i-z)_{\rm Gaia}$ & 97\% (66) & 100\% (5) & 57\% (1080) \\
 & & $+a^*,(i-z)_{\rm SDSS},S_{\rm Gaia},(i-z)_{\rm Gaia}$ & 97\% (66) & 100\% (3) & 57\% (1082) \\
 & & $+H,a^*,S_{\rm Gaia}$ & 97\% (66) & 89\% (9) & 57\% (1076) \\
\hline \noalign{\smallskip}
623 Chimaera & DES & $+H$ & 78\% (9) & 100\% (1) & 49\% (109) \\
 & & $+p_V$ & 80\% (5) & 100\% (4) & 65\% (26) \\
 & & $+H,p_V$ & 80\% (5) & 100\% (1) & 69\% (29) \\
 & Gaia DR3 & $+H$ & 75\% (12) & 50\% (2) & 50\% (140) \\
 & & $+H,p_V$ & 75\% (12) & 100\% (1) & 48\% (124) \\
 & $p_V<0.12$ & $+S_{\rm Gaia},(i-z)_{\rm Gaia}$ & 90\% (39) & 71\% (7) & 43\% (220) \\
 & & $+a^*,(i-z)_{\rm SDSS},S_{\rm Gaia},(i-z)_{\rm Gaia}$ & 90\% (39) & 100\% (1) & 44\% (226) \\
 & & $+H,a^*,S_{\rm Gaia}$ & 90\% (39) & 71\% (7) & 43\% (220) \\
\hline \noalign{\smallskip}
302 Clarissa & DES & $+H$ & 100\% (6) & 100\% (1) & 62\% (24) \\
 & & $+p_V$ & 100\% (4) & 50\% (2) & 84\% (32) \\
 & Gaia DR3 & $+p_V$ & 100\% (1) & 67\% (3) & 48\% (148) \\
 & & $+H,p_V$ & 100\% (1) & 100\% (1) & 29\% (7) \\
 & $p_V<0.12$ & $+a^*,(i-z)_{\rm SDSS}$ & 100\% (15) & 0\% (1) & 62\% (21) \\
 & & $+S_{\rm Gaia},(i-z)_{\rm Gaia}$ & 100\% (15) & 100\% (1) & 57\% (21) \\
\hline \noalign{\smallskip}
329 Svea & DES & $+H,p_V$ & 100\% (1) & 100\% (1) & 62\% (8) \\
\hline \noalign{\smallskip}
All & DES & $+H$ & 86\% (152) & 85\% (13) & 36\% (4553) \\
 & & $+p_V$ & 99\% (90) & 93\% (27) & 62\% (829) \\
 & & $+H,p_V$ & 99\% (90) & 100\% (13) & 64\% (614) \\
 & Gaia DR3 & $+H$ & 86\% (205) & 40\% (15) & 35\% (4835) \\
 & & $+p_V$ & 89\% (189) & 72\% (32) & 37\% (4794) \\
 & & $+H,p_V$ & 89\% (189) & 93\% (14) & 40\% (3332) \\
 & $p_V<0.12$ & $+a^*,(i-z)_{\rm SDSS}$ & 94\% (664) & 76\% (71) & 38\% (5965) \\
 & & $+S_{\rm Gaia},(i-z)_{\rm Gaia}$ & 94\% (664) & 79\% (81) & 39\% (5850) \\
 & & $+a^*,(i-z)_{\rm SDSS},S_{\rm Gaia},(i-z)_{\rm Gaia}$ & 94\% (664) & 90\% (30) & 39\% (5901) \\
 & & $+H,a^*,S_{\rm Gaia}$ & 94\% (664) & 81\% (70) & 39\% (5861) \\
\hline
\end{tabular}
\vspace{-1mm}
\tablefoot{Columns 4--6 show the percentage of primitive asteroids, with the number of asteroids classified by the stated survey in brackets. For networks trained without colour information, the test is taxonomic: C-complex in DES \citep{10.1093/mnras/stad3466}, or C-, B-, X- or D-type in Gaia DR3 \citep{delbo2026}. For networks trained on colour the test is $p_V<0.12$. 
Families with no testable candidates are omitted.}
\end{table*}
\twocolumn

\section{Glossary}

\subsection{Neural Network Terminology}

Artificial Neural Network (ANN): A computer model composed of interconnected units (neurons) arranged in layers, used here for supervised classification of asteroid family membership.

Multi-Layer Perceptron (MLP):
A feedforward ANN consisting of fully connected layers, where each neuron in one layer is connected to all neurons in the next.

Neuron: A basic computational unit that takes a weighted sum of inputs and applies a non-linear activation function.

Weights and Biases:
Trainable parameters of the network. Weights control the strength of connections between neurons, while biases allow additional flexibility in the transformation.

Input Layer:
The first layer of the network, which receives the input features (e.g. $a_p$, $e_p$, $\sin{i_p}$, and physical properties).

Hidden Layers:
Intermediate layers that transform inputs into higher-level representations through successive linear and non-linear operations.

Dropout Layer:
A layer in-between the hidden layers of a network which randomly sets the output of the previous layer's neurons to zero. This encourages the network to learn to handle missing data or noise to improve stability.

Output Layer:
The final layer of the network, producing class scores for each possible asteroid family.

Activation Function:
A non-linear function applied to neuron outputs. This work primarily uses GELU and Leaky ReLU for improved stability.

Logits:
The raw network outputs prior to normalisation.

Softmax Function:
A function that converts logits into a probability distribution over classes.

Loss Function:
A scalar quantity measuring the difference between predicted and true labels. In this work, Loss is defined as the categorical cross-entropy:
\begin{equation}
    \mathcal{L} = - \sum_i y_i \log(\hat{y}_i)
\end{equation}
where $y_i$ is the true label and $\hat{y}_i$ is the predicted probability.

Backpropagation:
The process of computing gradients of the Loss function with respect to network parameters by propagating errors backward through the network.

Gradient Descent:
An optimisation method that updates parameters in the direction that minimises the Loss function.

Optimiser:
An algorithm that determines how gradients are used to update model parameters. This work primarily uses AdamW.

Learning Rate ($\eta$):
Controls the size of parameter updates during optimisation.

Weight Decay ($\lambda$):
A regularisation term that penalises large parameter values to reduce overfitting.

Epoch:
One complete pass of a network through the training dataset during the training process.

Batch Size:
The number of samples used to compute a single parameter update.

Validation Set:
A subset of data used to monitor model performance during training.

Early Stopping:
A method that halts training when validation performance no longer improves.

Overfitting:
A condition where a model learns noise or specific features of the training data that do not generalise.

Inference:
The application of a trained model to unseen data.

Prediction Confidence:
The probability assigned to the most likely class.

Ensemble:
A method that combines multiple ANNs or independent training runs.

Mixture of Experts (MoE):
An ensemble framework where multiple specialised models, often trained on different feature sets, are combined through a learned gated network to produce a final prediction.

True positive (TP):
Outcome of a correctly positive prediction, i.e. both the predicted and actual label are positive. In this study, a TP occurred when the ANN assigned a given asteroid to the same family as \citet{Nes2015,Nesvorn2024}.

True negative (TN):
Outcome of a correctly negative prediction, i.e. both the predicted and actual labels are negative.  In this study, a TN for a given family occurs when neither the ANN nor \citet{Nes2015,Nesvorn2024} assign an asteroid to that family.

False positive (FP):
Outcome of an incorrectly positive prediction, i.e.~the predicted label is positive but the actual label is negative. In this study, an FP for a given family occurs when the ANN assigns an asteroid to that family while \citet{Nes2015, Nesvorn2024} list it in a different family or in the background.

False negative (FN):
An incorrectly negative prediction, i.e. the predicted label is negative, but the actual label is positive. In this study, an FN for a given family occurs when \citet{Nes2015, Nesvorn2024} list an asteroid in that family and the ANN assigns it to a different family or to the background. Counts are made separately for each family (Sec.~\ref{Validation}), so an asteroid listed in one family but assigned to another is an FN for the first family and an FP for the second.

Feature Space:
The multi-dimensional space defined by the chosen input features.

\subsection{Asteroid and Dynamical Terminology}

Proper Elements ($a_p$, $e_p$, $\sin{i_p}$):
Long-term averaged orbital parameters used to identify asteroid families.

Asteroid Family:
A group of asteroids sharing a common origin, typically formed through collisional disruption.

Parent Body:
The original or largest remnant associated with an asteroid family.

Family Core:
The dense central region of a family in proper element space, typically identified using the HCM algorithm. In this work, they are the asteroids labelled as family members by \citet{Nes2015, Nesvorn2024}.

Family Halo:
A more diffuse orbital population of family asteroids extending beyond the core set and not identified as such by \citet{Nes2015, Nesvorn2024}.

Background Population:
Asteroids not belonging to either of the above two populations.

Hierarchical Clustering Method (HCM):
A method that links asteroids based on distances in proper element space using a defined threshold.

Cut-off Velocity ($\delta v$):
The distance threshold in HCM that determines whether two objects are considered linked.

\end{appendix}

\end{document}